\documentclass[conference,compsoc]{IEEEtran}

\usepackage[T1]{fontenc}
\usepackage[utf8]{inputenc}
\usepackage[kerning,spacing]{microtype}

\usepackage[nocompress]{cite}
\usepackage{url}
\usepackage{graphicx}

\usepackage{tikz}
\usetikzlibrary{arrows.meta,calc}

\usepackage{doc}
\usepackage{framed}
\usepackage{booktabs}
\usepackage{adjustbox}
\usepackage{amsmath}
\usepackage{amsfonts}

\usepackage{amsthm}
\usepackage{xspace}

\newtheorem{proposition}{Proposition}
\newtheorem{theorem}{Theorem}

\usepackage{algorithm}
\usepackage[noend]{algpseudocode}
\usepackage{mathtools}
\usepackage[most]{tcolorbox}
\usepackage{fancyvrb}
\usepackage{lineno}
\usepackage[dvipsnames]{xcolor}
\usepackage{pgfplots,pgf}
\usepgfplotslibrary{groupplots}
\newcommand{\F}{\mathbb{F}}

\usepackage[normalem]{ulem} %

\usepackage{xcolor}

\usepackage[normalem]{ulem}

\usepackage{hyperref}
\hypersetup{
  colorlinks,
  linkcolor={green!80!black},
  citecolor={red!70!black},
  urlcolor={blue!70!black}
}
\usepackage{xparse}
\newcommand{\bnm}{\begin{newmath}}
\newcommand{\enm}{\end{newmath}}

\newcommand{\bea}{\begin{eqnarray*}}%
\newcommand{\eea}{\end{eqnarray*}}%

\newcommand{\bne}{\begin{newequation}}
\newcommand{\ene}{\end{newequation}}

\newcommand{\bal}{\begin{newalign}}
\newcommand{\eal}{\end{newalign}}

\newenvironment{newalign}{\begin{align}%
\setlength{\abovedisplayskip}{4pt}%
\setlength{\belowdisplayskip}{4pt}%
\setlength{\abovedisplayshortskip}{6pt}%
\setlength{\belowdisplayshortskip}{6pt} }{\end{align}}

\newenvironment{newmath}{\begin{displaymath}%
\setlength{\abovedisplayskip}{4pt}%
\setlength{\belowdisplayskip}{4pt}%
\setlength{\abovedisplayshortskip}{6pt}%
\setlength{\belowdisplayshortskip}{6pt} }{\end{displaymath}}

\newenvironment{newequation}{\begin{equation}%
\setlength{\abovedisplayskip}{4pt}%
\setlength{\belowdisplayskip}{4pt}%
\setlength{\abovedisplayshortskip}{6pt}%
\setlength{\belowdisplayshortskip}{6pt} }{\end{equation}}

\newcounter{mytable}
\def\mytable{\begin{centering}\refstepcounter{mytable}}
\def\endmytable{\end{centering}}

\newcounter{myfig}
\def\myfig{\begin{centering}\refstepcounter{myfig}}
\def\endmyfig{\end{centering}}

\newlength{\saveparindent}
\newlength{\saveparskip}
\newcommand{\E}{{\rm I\kern-.3em E}}

\renewcommand{\eqref}[1]{\mbox{Equation~(\ref{#1})}}

\def \part {part}

\renewcommand{\paragraph}[1]{\vspace*{6pt}\noindent\textbf{#1}\;}

\def \blackslug{\hbox{\hskip 1pt \vrule width 4pt height 8pt
    depth 1.5pt \hskip 1pt}}
\def \qed{\quad\blackslug\lower 8.5pt\null\par}

\newcounter{mynote}[section]

\newcommand\ignore[1]{}

\newcounter{rcnote}[section]

\newcounter{mrnote}[section]

\newcounter{fknote}[section]

\newcounter{anote}[section]

\DeclareMathSymbol{\mlq}{\mathord}{operators}{``}
\DeclareMathSymbol{\mrq}{\mathord}{operators}{`'}

\newcommand{\rhf}[2]{R_{f, \gamma}}

\def\F{\ensuremath{\mathbb{F}}\xspace}

\DeclareDocumentCommand{\edist}{o o}{
  \ensuremath{
    \IfNoValueTF{#1}{{d}}{{\sf d}(#1,#2)}
  }
}

\newcommand{\olrk}[1]{\ifx\nursymbol#1\else\!\!\mskip4.5mu plus 0.5mu\left(\mskip0.5mu plus0.5mu #1\mskip1.5mu plus0.5mu \right)\fi}

\NewDocumentCommand{\indseq}{ O{1} O{r} }{{#1}\ldots {#2}}

\newcommand{\xdownarrow}[1]{%
  {\left\downarrow\vbox to #1{}\right.\kern-\nulldelimiterspace}
}

\newcommand{\witness}[1]{\boxed{#1}}

\begin{document}

\title{SNARKUNSAT: Verifiable UNSAT at Scale}

\author{Ashwin Karthikeyan\textsuperscript{1},
Kuldeep S. Meel\textsuperscript{1,2},
Anwar Hithnawi\textsuperscript{1}
\\ \\
\textit{\textsuperscript{1}University of Toronto\quad
\textsuperscript{2}Georgia Institute of Technology}
\vspace{1.5em}}

\maketitle

\begin{abstract}
As AI-generated code enters production and safety-critical software grows increasingly complex, formal verification is becoming essential for establishing software correctness and security. A broad class of verification tasks reduces to Boolean unsatisfiability (UNSAT), for which solver-generated witnesses enable independent validation of solver verdicts. However, these witnesses can grow to tens of gigabytes within an hour of solving, and disclosing either the formula or the witness may expose sensitive implementation details of proprietary software. zk-SNARKs offer a promising approach to addressing both challenges simultaneously. However, existing approaches incur prohibitive computational and memory overhead due to their witness representations and shift the trust burden from the solver to an unverified implementation of a cryptographic proof system. We present \textsc{SnarkUnsat}, a SNARK for UNSAT, and its zero-knowledge counterpart, \textsc{zk-SnarkUnsat}. Our constraint system efficiently checks solver-produced witnesses by eliminating two major sources of overhead in prior approaches: padding every clause to the maximum clause width and materializing intermediate inference steps in the witness. As a result, the execution trace scales with the number of literal occurrences in the witness, rather than its padded and unfolded representation. To handle large witnesses within bounded memory, we partition the execution trace into shards, each provable within a configurable memory budget. The resulting shard certificates can either be recursively aggregated into a single succinct argument or verified directly by a Lean-implemented verifier with end-to-end machine-checked soundness, from parsing the formula to establishing UNSAT. On the SAT Competition 2025 benchmarks, \textsc{SnarkUnsat} and recursively aggregated \textsc{zk-SnarkUnsat} each certify all 148 solver-produced witnesses, whereas prior work certifies only 19.
\end{abstract}

\section{Introduction}

Formal verification has entered the lexicon of the general public over the past six months, owing to the power of LLMs both in authoring a growing share of deployed software and in exploiting vulnerabilities in existing systems, which has highlighted the crucial role formal verification is poised to play in securing critical systems. The evolving trend in the field is to rely on interactive theorem provers for high-level specification and proof synthesis, which in turn rely on underlying symbolic tools. In this paper, we focus on the workhorse of most symbolic tools: SAT solvers. SAT solving underpins a wide range of verification tools, including interactive theorem provers such as Lean~\cite{MU21,BBC+25}, SMT solvers~\cite{BBB+22,DB08}, and bounded model checkers such as CBMC~\cite{KT14,KST23}.

For most verification tasks, {\em correctness} is established by encoding the desired system and the specification as a Boolean formula such that the resulting formula is satisfiable if there exists a violation of the property. Consequently, if there is no violation of the property, the resulting formula should be unsatisfiable (UNSAT).
For SAT-based verification to provide trustworthy correctness guarantees, solver verdicts must be independently checkable. A satisfying assignment identifies a concrete execution that violates the specification and can be checked by evaluating the formula, whereas an UNSAT verdict asserts that no such execution exists.

Since SAT solvers are large, highly optimized programs that are themselves susceptible to bugs~\cite{BLB10}, their UNSAT verdicts must be independently validated. Accordingly, modern SAT solvers accompany an UNSAT verdict with a proof of unsatisfiability that can be independently validated by a formally verified checker, thereby removing the solver from the trusted computing base. We refer to these proofs as \emph{witnesses} and to their checkers as \emph{witness checkers}, to distinguish them from cryptographic proofs.

The presence of witnesses, while improving trust in the output of SAT solvers, presents a significant scalability challenge, as
UNSAT witnesses can grow to tens of gigabytes within an hour of solving and reach up to 2~petabytes for hard instances~\cite{H18,HKM16}. Furthermore, conventional witness checking requires disclosing both the formula and the witness to the verifier. For proprietary software, such disclosure is often infeasible, since the formula encodes the program's behavior, and the witness may likewise reveal sensitive implementation details. A vendor wishing to convince a customer or auditor that its software satisfies a safety property therefore needs a way to certify unsatisfiability without revealing either. Similar concerns arise in cryptanalysis, where researchers may need to substantiate an improved attack without disclosing details that could compromise deployed systems~\cite{BZG+26}. Privacy-preserving UNSAT verification could enable such responsible disclosure of classical cryptanalytic results~\cite{KLM+26,ACJ+17}. Moreover, the demand for privacy-preserving verification is also emerging in industry. For instance, Harmonic\footnote{\url{https://www.harmonic.fun/}} offers products that seek to certify the memory safety of a program without revealing the proof, since releasing the proof may expose information about the underlying proprietary technology.

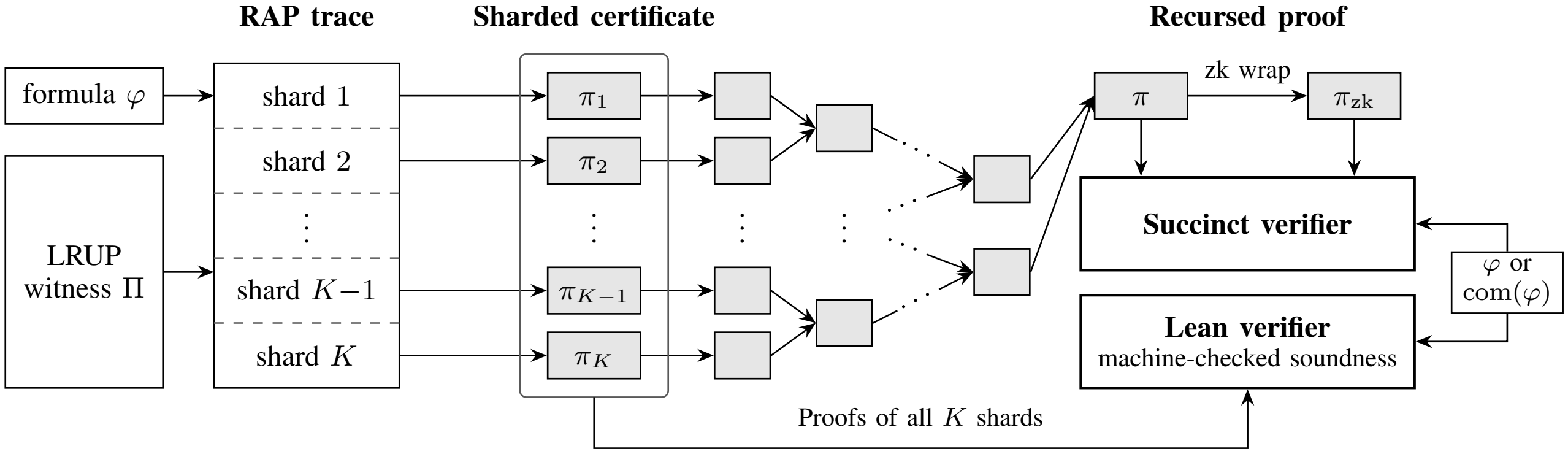
\begin{figure*}
    \centering
    \begin{tikzpicture}[
  font=\small,
  >={Stealth[length=5pt,width=4pt]},
  line width=0.5pt,
  box/.style={draw, minimum width=1.7cm, inner sep=2pt, align=center},
  artifact/.style={text height=1.6ex, text depth=.4ex, draw, fill=black!10, minimum width=1.0cm, minimum height=0.5cm, inner sep=1pt},
  inner/.style={draw, fill=black!10, minimum width=0.6cm, minimum height=0.5cm, inner sep=1pt},
  verifier/.style={draw, line width=0.8pt, minimum width=3.6cm, minimum height=1.0cm, align=center, inner sep=3pt},
  title/.style={align=center, text height=1.6ex, text depth=.4ex, font=\small\bfseries},
  sub/.style={align=center, text height=1.6ex, text depth=.4ex, font=\footnotesize, text=black!70},
  act/.style={text height=1.6ex, text depth=.4ex, font=\footnotesize},
]
 
\node[box, minimum height=0.6cm] (phi) at (1.0,1.4) {formula $\varphi$};
\node[box, minimum height=2.5cm] (Pi)  at (1.0,-0.5) {LRUP\\witness $\Pi$};
 
\def\tx{3.4}
\draw (\tx-1.0,1.75) rectangle (\tx+1.0,-1.75);
\foreach \y in {1.05,0.35,-0.35,-1.05} \draw[dashed, black!60] (\tx-1.0,\y) -- (\tx+1.0,\y);
\node at (\tx,1.4)   {shard $1$};
\node at (\tx,0.7)   {shard $2$};
\node at (\tx,0.08)  {$\vdots$};
\node at (\tx,-0.7)  {shard $K{-}1$};
\node at (\tx,-1.4)  {shard $K$};
\node[title] at (\tx,2.25)  {RAP trace};
 
\def\cx{6.5}
\node[artifact] (p1) at (\cx,1.4)   {$\pi_1$};
\node[artifact] (p2) at (\cx,0.7)   {$\pi_2$};
\node                at (\cx,0.08)  {$\vdots$};
\node[artifact] (p3) at (\cx,-0.7)  {$\pi_{K-1}$};
\node[artifact] (pK) at (\cx,-1.4)  {$\pi_K$};
\node[title] at (\cx,2.25)  {Sharded certificate};
 
\def\fx{8.1}
\node[inner] (f1) at (\fx,1.4)  {};
\node[inner] (f2) at (\fx,0.7)  {};
\node        at (\fx,0.08) {$\vdots$};
\node[inner] (f3) at (\fx,-0.7) {};
\node[inner] (fK) at (\fx,-1.4) {};
 
\def\mx{9.2}
\def\lx{10.9}
\def\rx{12.4}
\node[inner] (n1) at (\mx,1.05)  {};
\node        at (\mx,0.08) {$\vdots$};
\node[inner] (n2) at (\mx,-1.05) {};
\node[inner] (c1) at (\lx,0.5)  {};
\node[inner] (c2) at (\lx,-0.5) {};
\node[artifact] (pi)  at (\rx,1.4) {$\pi$};
\node[artifact] (pzk) at (\rx+2.3,1.4) {$\pi_{\mathrm{zk}}$};
\node[title] at (\rx+1.15,2.25)  {Recursed proof};
 
\draw[->] (phi.east) -- (\tx-1.0,1.4);
\draw[->] (Pi.east) -- (\tx-1.0,-0.5);
\draw[->] (\tx+1.0,1.4)  -- (p1.west);
\draw[->] (\tx+1.0,0.7)  -- (p2.west);
\draw[->] (\tx+1.0,-0.7) -- (p3.west);
\draw[->] (\tx+1.0,-1.4) -- (pK.west);
\draw[->] (p1.east) -- (f1.west);
\draw[->] (f1.east) -- (n1.west);
\draw[->] (p2.east) -- (f2.west);
\draw[->] (f2.east) -- (n1.west);
\draw[->] (p3.east) -- (f3.west);
\draw[->] (f3.east) -- (n2.west);
\draw[->] (pK.east) -- (fK.west);
\draw[->] (fK.east) -- (n2.west);
\draw[->] (n1.east) -- node[pos=0.45, sloped, fill=white, inner sep=1pt] {$\cdots$} (c1.west);
\draw[->] (n2.east) -- node[pos=0.45, sloped, fill=white, inner sep=1pt] {$\cdots$} (c2.west);
\draw[->] (\mx+0.65,0.22) -- node[pos=0, sloped, fill=white, inner sep=1pt] {$\cdots$} (c1.west);
\draw[->] (\mx+0.65,-0.22) -- node[pos=0, sloped, fill=white, inner sep=1pt] {$\cdots$} (c2.west);
\draw[->] (c1.east) -- (pi.west);
\draw[->] (c2.east) -- (pi.west);

\node[verifier] (succ) at (\rx+1.15,0.02) {\textbf{Succinct verifier}};
\node[verifier] (lean) at (\rx+1.15,-1.25) {\textbf{Lean verifier}\\[-1pt]{\footnotesize machine-checked soundness}};
\node[box, minimum width=1.2cm, minimum height=0.6cm, font=\footnotesize] (phi2) at (\rx+3.95,-0.615) {$\varphi$ or\\$\mathrm{com}(\varphi)$};
\draw[->] (phi2.north) |- (succ.east);
\draw[->] (phi2.south) |- (lean.east);
\draw[rounded corners=2pt, black!65] (\cx-0.8,1.85) rectangle (\cx+0.8,-1.85);
\draw[->] (\cx,-1.85) -- (\cx,-2.4) -- node[above, act, pos=0.5, yshift=1.5pt] {Proofs of all $K$ shards} (\rx+1.15,-2.4) -- (lean.south);
\draw[->] (pi.east) -- node[above, act] {zk wrap} (pzk.west);
\draw[->] (pi.south) -- (pi.south |- succ.north);
\draw[->] (pzk.south) -- (pzk.south |- succ.north);
 
\end{tikzpicture}
    \caption{Overview of \textsc{SnarkUnsat} and \textsc{zk-SnarkUnsat}}
    \label{fig:overview}
\end{figure*}

Zero-knowledge proofs are a natural fit for this setting, as they allow a prover to convince a verifier that it holds a valid UNSAT witness without revealing the committed formula or its witness. For such a proof to be practical, it should also be succinct, so the verifier need neither receive nor process the potentially massive witness, and non-interactive, so a single proof can be published and independently verified by anyone. Zero-knowledge succinct non-interactive arguments of knowledge (zk-SNARKs)~\cite{GMR85,BCCT12,BBHR18} provide precisely these guarantees.
The challenge, however, lies in realizing these guarantees at the scale of modern SAT solving.

ZK-ProVer~\cite{KWLL25}, the state of the art in non-interactive zero-knowledge UNSAT verification, builds on \textsc{ZkUnsat}~\cite{LAH+22} to achieve succinctness and non-interactivity. Despite this advance, two fundamental challenges remain: scaling proof generation to large solver-produced witnesses and ensuring the trustworthiness of the cryptographic verification pipeline.
First, scalability is limited primarily by two sources of overhead in the witness representation.
ZK-ProVer converts
solver-produced witnesses~\cite{CHH+17,PFB23} into the format required by
\textsc{ZkUnsat}, explicitly materializing intermediate resolvents that the
original witness leaves implicit; we show that this conversion alone can
inflate the witness representation by orders of magnitude (Section~\ref{sec:unfolding-and-padding-overhead}).
In addition, it pads every clause to the length of the largest clause, forcing
even short clauses to incur the computational and memory costs of the longest.
These overheads compound during proof generation, severely limiting the size of witnesses that can be certified.
Second, neither system resolves the trust problem that motivated independent
witness checking in the first place: both shift trust from the SAT solver to an
unverified cryptographic proof system, where implementation bugs or protocol
flaws can undermine the claimed UNSAT guarantee.

We present \textsc{SnarkUnsat}, a SNARK for UNSAT, and \textsc{zk-SnarkUnsat}, its zero-knowledge variant. To overcome the scalability limitations of prior work, we design a Randomized Algebraic intermediate representation with Preprocessing (RAP) that eliminates both sources of witness representation overhead through two techniques:
(a) we eliminate clause padding by storing one literal per row, so each clause occupies space proportional to its length, while vector lookup arguments~\cite{H22} and local constraints enable lookups of entire clauses in this representation, and (b) we verify derived clauses through Reverse Unit Propagation (RUP) inference chains without materializing their intermediate states in the execution trace. To accommodate witnesses whose execution traces exceed available prover memory, we partition the execution trace into shards, each committed to and proved within a configurable memory budget. The resulting shard certificates can be recursively aggregated into a single succinct, non-interactive argument or checked directly by our Lean verifier.
To address the trust gap left by prior work, we establish this verifier's soundness through a machine-checked theorem covering the entire path from parsing the formula to establishing UNSAT, with a concrete adaptive soundness bound in the ideal permutation model.

We evaluate our systems on 148 UNSAT witnesses from the SAT Competition 2025~\cite{SATCompetition2025}, a benchmark suite designed to test the limits of modern SAT solvers. Within 10{,}000\,s, \textsc{SnarkUnsat} and recursively aggregated \textsc{zk-SnarkUnsat} produce succinct certificates for all 148 instances, while ZK-ProVer certifies only 19. Even without sharding, \textsc{zk-SnarkUnsat} achieves up to $11\times$ faster proving and $19\times$ lower memory consumption than ZK-ProVer. Recursive aggregation further yields zero-knowledge certificates of approximately 2~MB, independent of the witness size.

\section{Background}\label{sec:prelims}

We review the relevant background on proofs of UNSAT and the construction of zk-SNARKs from RAPs.

\subsection{Proofs of UNSAT}\label{sec:prelims:proofs-of-unsat}
\paragraph{CNF Formulas.}
Let $V = \{x_1, \dots, x_m\}$ be a set of Boolean variables. A \emph{literal} is a variable $x_i$ or its negation $\lnot x_i$. A \emph{clause} is a disjunction of literals, $C = \ell_1 \lor \cdots \lor \ell_t$, which we identify with the set $\{\ell_1, \dots, \ell_t\}$. An assignment $\sigma \colon V \to \{0,1\}$ \emph{satisfies} a clause $C$ if at least one literal of $C$ is true under $\sigma$. The \emph{empty clause} $\bot$ contains no literals and is therefore unsatisfiable. A formula is in \emph{conjunctive normal form} (CNF) if it is a conjunction of clauses, $\varphi = C_1 \land \cdots \land C_n$. An assignment satisfies $\varphi$ if it satisfies every clause $C_i$, and $\varphi$ is \emph{unsatisfiable} (UNSAT) if no assignment satisfies it.

\paragraph{Clausal Refutations.} A machine-checkable clausal witness of UNSAT, such as a resolution witness~\cite{ZM03} or a reverse unit propagation (RUP) witness~\cite{GN03, G08}, is a sequence of clauses that are added to the input formula one at a time, each justified by an inference rule that preserves satisfiability. If the sequence ends with the empty clause, the extended formula is unsatisfiable, and hence so is the input formula. We next describe resolution and RUP witnesses.

\paragraph{Resolution Witness.} Let $C = (\ell_1 \lor \cdots \lor \ell_t \lor v)$ and $C' = (\ell'_1 \lor \cdots \lor \ell'_k \lor \lnot v)$ be two clauses containing the complementary literals $v$ and $\lnot v$. Their \emph{resolvent} on $v$ is the clause $C_r = (\ell_1 \lor \cdots \lor \ell_t \lor \ell'_1 \lor \cdots \lor \ell'_k)$, and $C$ and $C'$ are its \emph{premise} clauses. A \emph{resolution step} is the derivation of the resolvent from two premise clauses; it preserves satisfiability because every assignment that satisfies both premises also satisfies the resolvent. A \emph{resolution proof} of the unsatisfiability of a formula $\varphi$ is a sequence of clauses $D_1, \dots, D_r$ such that each $D_i$ is the resolvent of two clauses, each of which is either a clause of $\varphi$ or a previously derived clause $D_j$ with $j < i$, and $D_r$ is the empty clause. Following our earlier convention, we refer to such proofs as \emph{resolution witnesses}. In practice, modern SAT solvers often derive a clause through a \emph{chain} of inferences, which can be checked by a chain of resolution steps in which each resolvent serves as a premise of the next and the final resolvent is the derived clause. To reduce witness size, solvers emit only the final resolvent of each chain and leave the intermediate resolvents implicit.

\paragraph{Reverse Unit Propagation (RUP).} \label{sec:prelims:rup} 
An RUP chain justifies adding a clause to a formula without changing its satisfiability. We say that a set of literals $\gamma$ \emph{falsifies} a literal $\ell$ if $\lnot \ell \in \gamma$, and that $\gamma$ falsifies a clause if it falsifies all of its literals. A sequence of clauses $C'_1, \dots, C'_k$ of a CNF formula $\varphi$ forms an \emph{RUP chain} for a clause $C = (\ell_1 \lor \cdots \lor \ell_t)$ with respect to $\varphi$ if the following holds. Let $\gamma_0 = \{\lnot \ell_1, \dots, \lnot \ell_t\}$ be the set of negated literals of $C$. For $i = 1, \dots, k-1$, the clause $C'_i$ contains exactly one literal $\ell'_i$ not falsified by $\gamma_{i-1}$, and we set $\gamma_i := \gamma_{i-1} \cup \{\ell'_i\}$. Finally, the clause $C'_k$ is falsified by $\gamma_{k-1}$, yielding a \emph{conflict}. Such a chain shows that an assignment that satisfies $\varphi$ but not $C$ must set every literal in $\gamma_{k-1}$ to true, so the assignment cannot satisfy the clause $C'_k$ of $\varphi$, contradicting the assumption that it satisfies $\varphi$. Thus $\varphi$ implies $C$. An \emph{RUP proof} of the unsatisfiability of a formula $\varphi$, which we likewise call an \emph{RUP witness}, is a sequence of clauses $D_1, \dots, D_r$ such that each $D_i$ has an RUP chain with respect to $\varphi \land D_1 \land \cdots \land D_{i-1}$, and $D_r$ is the empty clause.

\subsection{zk-SNARKs from RAPs}\label{sec:prelims:snarks-from-raps}
\paragraph{SNARKs \& zk-SNARKs.}
Let $R$ be a binary relation consisting of pairs $(x, w)$ of \emph{statements} $x$ and \emph{witnesses} $w$ such that $|w| \leq p(|x|)$ for some polynomial $p$. An \emph{argument of knowledge} for $R$ is a protocol between a probabilistic polynomial-time prover and verifier satisfying (i) \emph{completeness:} an honest prover holding $(x, w) \in R$ makes the verifier accept; and (ii) \emph{knowledge soundness:} whenever a polynomial-time prover makes the verifier accept a statement $x$, a witness $w$ with $(x, w) \in R$ can be efficiently extracted from that prover, except with negligible probability. The argument is \emph{non-interactive} if it consists of a single prover message $\pi$, called the argument or the \emph{certificate}, and \emph{succinct} if the certificate size $|\pi|$ and the verification time, beyond the cost of reading $x$, are sublinear in $|w|$.\footnote{This is a relaxed notion of succinctness. Some sources require the proof size to be polylogarithmic in $|w|$, or even constant.} A succinct non-interactive argument of knowledge (SNARK) is an argument with all these properties. A SNARK that is \emph{zero-knowledge}~\cite{GMR85}, i.e., the verifier learns nothing beyond the validity of the statement, is called a zk-SNARK.

\paragraph{AIRs.} Let $\F$ be a finite field. A constraint system is in \emph{algebraic intermediate representation} (AIR)~\cite{B21} when it constrains a table of values over $\F$, called the \emph{execution trace}, through low-degree polynomial identities called local constraints. In this paper, each local constraint is either a \emph{transition constraint}, a polynomial identity over two consecutive rows, or a \emph{boundary constraint}, a polynomial identity over the first or last row. An execution trace \emph{satisfies} the AIR if every constraint holds on every row where it is enforced.

\paragraph{Lookup Arguments.} A lookup argument proves that every value in a sequence of queries $Q = (q_0, \dots, q_{n-1})$ occurs in a table $T = (t_0, \dots, t_{N-1})$. We use LogUp~\cite{H22}, in which the prover supplies a multiplicity $m_j$ for each table entry $t_j$. If $\F$ has characteristic $p > n$, every query occurs in the table if and only if, for some choice of multiplicities,
\[
  \sum_{i=0}^{n-1} \frac{1}{X - q_i} \;=\; \sum_{j=0}^{N-1} \frac{m_j}{X - t_j}.
\]
The verifier checks this identity at a random point $\alpha \in \mathbb{K}$, where $\mathbb{K}$ is typically an extension field of $\F$; a false claim passes with probability below $2(n+N)/|\mathbb{K}|$. When queries and table entries are vectors, each is compressed into a single element of $\mathbb{K}$ by a random linear combination with a second challenge $\beta \in \mathbb{K}$. Throughout this paper, we say that the table $T$ \emph{provides} values and the queries $Q$ \emph{consume} them. We refer to a lookup argument connecting a set of queries to a table of provided values as a \emph{lookup bus}.

\paragraph{RAPs.}
The LogUp sum is accumulated in a trace column that depends on $\alpha$, which the verifier samples only after the queries, table, and multiplicities are fixed. An AIR, however, has no column that can depend on verifier randomness. A \emph{randomized AIR with preprocessing} (RAP) adds a second stage: the prover commits to a \emph{main trace}, receives challenges, and commits to an \emph{auxiliary trace} over $\mathbb{K}$, whose columns and constraints may depend on the challenges. A RAP may also contain \emph{preprocessed} columns, which are fixed in advance and do not depend on the witness. For LogUp, an auxiliary column $\phi$ accumulates the sum through the transition constraint $\phi_{i+1} = \phi_i + m_{i+1}/(\alpha - t_{i+1}) - s_{i+1}/(\alpha - q_{i+1})$, enforced with denominators cleared, where $s_i \in \{0,1\}$ marks query rows, and the lookup holds if the final value of $\phi$ is zero. When queries and table lie in different traces, each trace exposes its final sum, and the verifier checks that the sums add to zero.

\paragraph{From RAPs to zk-SNARKs.}
Let $H = \langle g \rangle \subseteq \mathbb{F}^*$ be a multiplicative subgroup of order $n$. Each trace column $(a_{0,i}, \dots, a_{n-1,i})$ is identified with the unique polynomial $t_i \in \mathbb{F}[X]$ of degree less than $n$ satisfying $t_i(g^j) = a_{j,i}$ for all $0 \le j < n$. A constraint then holds on every row where it is enforced exactly when its composition with the trace polynomials, in which the next row is read through $t_i(gX)$, is divisible by $Z_D(X) = \prod_{h \in D}(X - h)$, where $D = \{g^j : \text{the constraint is enforced on row } j\} \subseteq H$. A RAP thus becomes a polynomial IOP: the prover sends the two trace stages as oracles, with the challenges in between, followed by the quotient by $Z_D$, and the verifier checks the resulting polynomial identity at a random $z \in \mathbb{K}$. Instantiating the oracles with a FRI-based polynomial commitment~\cite{BBHR18FRI, BBHR18} and applying the BCS transformation~\cite{BCS16} yields a SNARK in the random oracle model. Plonky3~\cite{Plonky3} implements the prover, verifier and the zero-knowledge transformation required in this pipeline for any RAP. 
The soundness of the resulting SNARK thus depends on the soundness of the constraint system and the underlying cryptographic protocol, including the lookup arguments, as well as the correctness of the verifier implementation.

\section{Related Work}\label{sec:prior-work}

Privacy-preserving verification of proprietary programs has been explored at
several levels of reasoning. zkPi~\cite{LOB24} proves Lean theorems,
\textsc{ZkSMT}~\cite{LKA+24} and \textsc{ZkPspace}~\cite{KLM+26} certify the
validity of SMT and quantified Boolean formulas, respectively, and
ZK-CEC~\cite{SHJ26} certifies the functional equivalence of circuits, all in
zero knowledge. zkMC~\cite{BGS+26} targets model checking and proves in zero knowledge that every  execution
of a secret system  satisfies a public temporal-logic
specification. Each of these systems works at the
level of the logic in which the specification is
stated. Our work is complementary and targets
the propositional encoding, to which bit-level verification conditions are
often reduced and where witnesses are largest.

The SAT community has developed a long line of 
witness formats and
checkers~\cite{ZM03,GN03,G08,JHB12,HHW13,HHW13DRUP,WHH14,CHH+17,CMS17,BCH22,THM21}
that make the verification of UNSAT witnesses scalable and
trustworthy. These checkers, however, require access to both the formula and the witness and must process the latter in its entirety, providing neither confidentiality nor succinct verification.
 Two lines of work
address privacy. \textsc{ZkUnsat}~\cite{LAH+22} and its optimizations certify
resolution witnesses for UNSAT with an interactive, VOLE-based protocol,
whereas ZK-ProVer~\cite{KWLL25} certifies them with a SNARK. We review each in
turn, focusing on how its design determines the witness parameters that drive
its cost.

\paragraph{\textsc{ZkUnsat}.}
\textsc{ZkUnsat}~\cite{LAH+22} is a commit-and-prove zero-knowledge protocol. In the commit phase, the prover encodes every input, derived, and intermediate resolvent clause as a separate univariate polynomial and commits to them using a zero-knowledge RAM~\cite{FKL+21}. Since the size of
their polynomial commitments reveals the degree, the protocol hides
individual clause lengths by fixing a public upper bound $W$ on the number of
literals in any clause of the witness. In the prove
phase, the prover and verifier retrieve the  premises of each resolution step and check the step
by verifying polynomial identities over the committed clauses. The verifier
learns only $W$ and an upper bound $L$ on the number of resolution steps.

This design has two limitations. First, the interactive transcript and the
verifier's work grow with the \emph{area} $L \cdot W$ of the
witness~\cite{LAH+22} rather than with its actual
size. We show that in practice this witness area 
can be orders of magnitude larger than the solver produced witness in
Section~\ref{sec:unfolding-and-padding-overhead}. Second, the protocol is interactive, so
every verifier must engage the prover in a fresh execution and no certificate exists that a third
party could check offline.

\paragraph{Optimizations to \textsc{ZkUnsat}.}
Follow-up work aims to reduce the cost incurred by each parameter in
\textsc{ZkUnsat}. $k$-Chain-\textsc{ZkUnsat}~\cite{KKMA26} and
ZK-CEC~\cite{SHJ26} use the interactivity of the
protocol to avoid permanently storing commitments to intermediate resolvents,
and \textsc{ZkPspace}~\cite{KLM+26} reduces the cost of maximum-clause-width padding by partitioning clauses into buckets and
padding each clause only to the maximum width within its bucket. ZK-CEC and
\textsc{ZkPspace} pay for this with additional leakage, namely the lengths of the compressed derivations and the
bucket widths and sizes, respectively. All three remain interactive.

\paragraph{ZK-ProVer.}
ZK-ProVer~\cite{KWLL25} uses a SNARK to produce succinct,
non-interactive certificates of UNSAT, making it our closest
baseline. However, its scalability is limited by the size
of its execution trace, which grows with the product $L \cdot W$
of the number of resolution steps and the maximum clause width.
Two aspects of its design contribute to this overhead.
First, its RAP represents each clause in one row, with
derived rows containing the clause and copies of its two
premises. Each clause is padded to a public width bound $W$,
so every derived row requires $3W$ literal columns, along
with additional columns scaling with $W$ to verify the
resolution step. Second, like \textsc{ZkUnsat}, each
derived clause must be justified by a single binary resolution
step, requiring solver-generated chained witnesses to be
unfolded and their intermediate resolvents materialized
as additional rows.
These two overheads compound, as every intermediate
resolvent introduced by unfolding must also be padded
to the maximum clause width.

\section{Overview}\label{sec:overview}

\textsc{SnarkUnsat} is a STARK-based~\cite{BBHR18}
system that takes a CNF formula and a witness of its unsatisfiability, 
and outputs a succinct certificate that anyone can
verify without access to the witness. Its zero-knowledge variant,
\textsc{zk-SnarkUnsat}, additionally hides both the formula and the witness
from the verifier. Figure~\ref{fig:overview} gives an overview of the proving
and verification pipeline. The prover first encodes the formula and the
witness as the execution trace of a RAP. Because the trace of a large witness
can exceed the prover's memory, it is split into shards that are proved
separately, each within a configurable memory budget. The resulting sharded
certificate can then be used in two ways: it can be checked directly by our
Lean verifier, whose soundness is established by a machine-checked proof, or
it can be aggregated recursively into a single succinct certificate. In the
remainder of this section, we first describe the verification setting we
target in this work and our threat and trust model. We then analyze
empirically why prior approaches do not scale: they unfold and pad the
solver's witness before proving it, which can inflate the witness by orders of
magnitude. Finally, we discuss the challenges in building a system that scales
to such witnesses and the key ideas behind our design.

\paragraph{Setting.} We consider a prover who
holds a CNF formula $\varphi$ and a witness $\Pi$
of its unsatisfiability, produced by a SAT solver, and who wants to convince a verifier that $\varphi$
is indeed unsatisfiable. We target two settings. In the first, the formula is public, but the
witness may be too large for the verifier to download or check, so the verifier wants
to validate the UNSAT claim without ever handling the witness. This is the setting that
\textsc{SnarkUnsat} addresses. In the second, the formula and
the witness are both confidential, for instance because they
encode proprietary software, and the verifier should learn nothing about
either. Here the verifier holds only a commitment to the formula, and
\textsc{zk-SnarkUnsat} convinces it that the committed formula is
unsatisfiable. Since a commitment alone does not say what the formula
encodes, we assume that a separate mechanism establishes that it correctly encodes the
underlying verification problem (e.g., program verification).

\paragraph{Threat \& Trust Model.} We assume a malicious prover, who may supply an invalid
witness or deviate arbitrarily from the proving
procedure. Neither the prover nor the SAT solver that produced the witness is
trusted. The verifier must nevertheless reject every false UNSAT claim,
except with the soundness error of the underlying cryptographic argument.
In the second setting, the certificate must also be
zero-knowledge: it should reveal nothing about the formula or the witness beyond the
padded dimensions of the execution traces and the number of shards
(Section~\ref{sec:protocol-analysis}).
Finally, soundness should hold
for the system as it is implemented. A
bug in the verifier implementation or an under-constrained constraint system
would let a malicious prover convince the verifier of a false statement even
if the protocol is sound. We therefore aim for a pipeline that keeps the trusted computing base
of verification as small as possible  by implementing the verifier in Lean
with machine-checked soundness guarantees.

\begin{figure*}[t]
    \centering
    \input{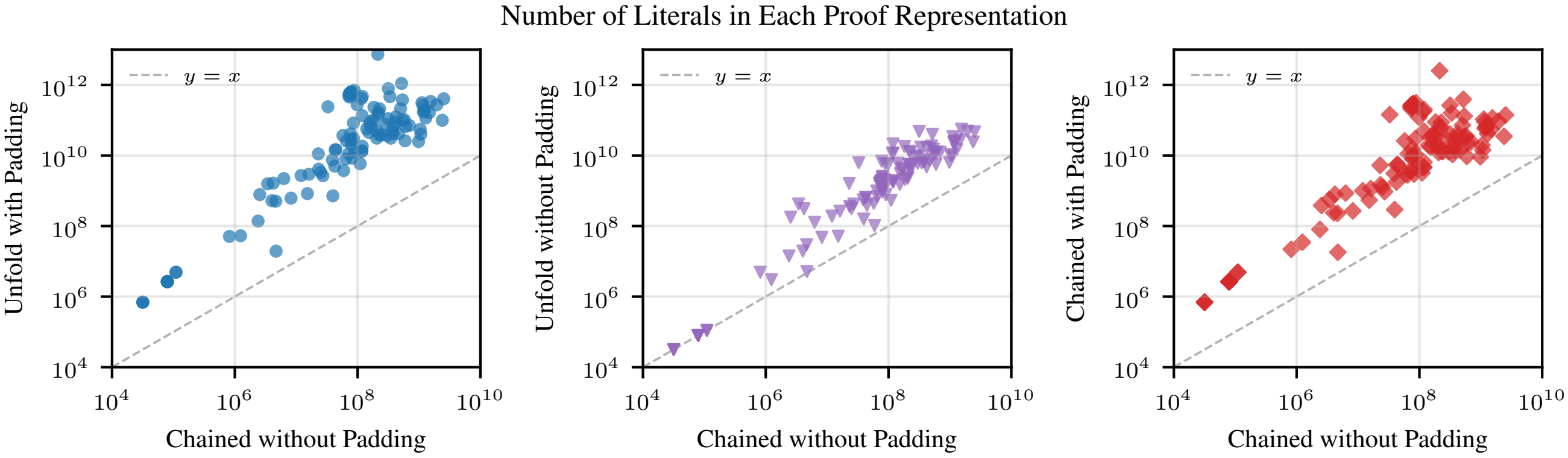}
    \caption{Literal counts of 118 UNSAT witnesses (SAT Competition 2025)
    under different representations, relative to the original chained
    witness.
    \emph{Left:} unfolded and padded to the maximum clause width, as required
    by \textsc{ZkUnsat} and ZK-ProVer. \emph{Middle:} unfolded only. \emph{Right:}
    padded only. Every point lies above the $x = y$ line: unfolding and
    padding each inflate the witness by roughly an order of magnitude, and
    their combination often by several.}
    \label{fig:sat25-analysis}
\end{figure*}

\subsection{The Cost of Unfolding and Padding}\label{sec:unfolding-and-padding-overhead}

As we briefly noted in our discussion of prior work
(Section~\ref{sec:prior-work}), the cost of \textsc{ZkUnsat}~\cite{LAH+22} and
ZK-ProVer~\cite{KWLL25} is governed by two parameters, the number of
resolution steps $L$ and the clause-width bound $W$. Both parameters refer to
the witness in the form that these systems certify, which differs from the
form in which solvers produce it. A solver derives each clause through a chain
of inferences and records only the final resolvent
(Section~\ref{sec:prelims:proofs-of-unsat}), and the clauses it records vary
widely in length. A solver-produced witness is therefore transformed in two
steps before it is certified. The first step, \emph{unfolding}, expands each
chain into individual resolution steps, so that every intermediate resolvent
becomes a derived clause of its own, which increases $L$. The second step,
\emph{padding}, extends every clause to $W$ literals, where $W$ is set by the
widest clause in the witness. Follow-up work has reduced the overhead of each
step in isolation, with ZK-CEC~\cite{SHJ26} and
$k$-Chain-\textsc{ZkUnsat}~\cite{KKMA26} targeting unfolding and
\textsc{ZkPspace}~\cite{KLM+26} targeting padding. 
As we show next, addressing the two overheads in isolation is not sufficient:
on solver-produced witnesses, each of them alone inflates the witness by about
an order of magnitude, and together they account for most of what these
systems certify.

We ran CaDiCaL v2.1.3~\cite{BFF+24} on the SAT Competition
2025 benchmarks and obtained 118 UNSAT witnesses, each
in its original chained form and in its unfolded form
(Section~\ref{sec:eval:setup} describes how we obtained them). We measure
the size of each representation by its total number of literal entries,
including the literals of the premise clauses that it cites. We use this
measure because it reflects what the prover must commit to, and prover time
and memory grow with it. Figure~\ref{fig:sat25-analysis} plots each
transformed representation against the original chained witness.

We begin with the combined effect of the two steps, comparing the unfolded and
padded witness with the original (Figure~\ref{fig:sat25-analysis}, left). Our
first observation is that the transformed witness is larger than the original
in every one of the 118 instances, by about $1{,}461\times$ on average and up to $34{,}500\times$. For a
typical witness, most of what these systems commit to and check is therefore
overhead introduced by the transformation, and only a small fraction
corresponds to the witness that the solver produced. This overhead is what
limits these systems in practice. In our evaluation (Section~\ref{sec:eval}), the unfolding process alone can produce more than 330\,GB of output within an hour.

We then consider the two steps separately. Our observation here is that each
of them accounts for roughly an order of magnitude on its own. Unfolding alone, with every clause kept at its actual
length, already increases the number of literals by about $27\times$ on average and up to $190\times$ (Figure~\ref{fig:sat25-analysis}, middle). The reason is that each
intermediate resolvent is written out once as a derived clause and then again
as a premise of the next step.

Padding is costly for a
different reason, namely that clause lengths are highly skewed. Averaged over
the 118 witnesses, the mean clause length is about 4 literals, whereas, on average, the
longest clause across all witnesses, counting intermediate resolvents, has about $2{,}174$
literals. Most clauses are therefore stored at a width far beyond what they
need. Concretely, averaged over the 118 witnesses, $98\%$ of the entries of a padded, chained witness carry no literal. As a
result, padding alone, applied to the original chained witness, increases its
size by at least an order of magnitude (Figure~\ref{fig:sat25-analysis},
right). The two overheads also compound, since the intermediate resolvents
that unfolding introduces must be padded as well.

These measurements determine our design
goals. Since each overhead is large on its own, removing only one of them
still leaves the witness an order of magnitude larger than the original:
avoiding padding does not reduce the cost of unfolding, and checking chains
directly does not reduce the cost of padding. A system that is to scale to solver-produced witnesses must therefore remove
both, and this requirement shapes the design of \textsc{SnarkUnsat}. It verifies chained witnesses as the solver emits them,
without unfolding, and it stores each clause at its actual length, without
padding. As a result, the size of its execution trace is proportional to the
number of literal occurrences in the original witness. This is what allows
\textsc{SnarkUnsat} to scale to large solver-produced witnesses.

\subsection{Our Approach}
\textsc{SnarkUnsat}
certifies a witness in the form in which the solver produced it. This
eliminates both the transformation required by prior systems and its
associated overhead. Realizing this, however, requires a constraint system
that (i)~stores each clause at its actual length and (ii)~checks inference
chains without materializing their intermediate resolvents. Neither requirement fits naturally into the structure of a RAP trace. Certifying large
witnesses in practice imposes two further requirements: (iii)~the prover's
memory must remain bounded, and (iv)~the verifier itself must be trustworthy.
Our construction meets these requirements with five building blocks, shown in
Figure~\ref{fig:overview}. Row-wise clause encoding and chain checking by unit
propagation address (i) and (ii) and yield a trace proportional to the
solver-produced witness. Sharding addresses (iii), at the price of a
certificate that contains one proof per shard. A machine-checked verifier for
these sharded certificates addresses (iv). Where a certificate of size
independent of the witness is needed, recursive aggregation compresses the
shard proofs into a single proof, at the cost of a larger trusted base.

\paragraph{Row-Wise Clause Encoding.} 
The clauses that the trace
must hold differ in length by orders of magnitude, so a layout that assigns
one row to each clause forces every row to be as wide as the widest clause. We
instead encode clauses row-wise: each literal occupies its own row, and a
clause spans as many consecutive rows as it has literals. The trace thus has a
small, constant number of columns, independent of the witness, and its size is
proportional to the number of literals it holds. A naive realization of this
encoding, however, is unsound, as it can cause the verifier to accept an
invalid witness. Derivations refer to earlier clauses through a lookup
argument, which matches individual rows. Once a clause spans several rows, a
malicious prover can therefore look up only a subset of its literals and use
this partial clause to justify a derivation that the full clause does not
support. We rule this out by attaching to each literal its position within the
clause and a flag that marks the last literal of the clause. These two values
allow a standard lookup argument to guarantee that every clause referenced in a
derivation is a complete copy of an input or previously derived clause
(Section~\ref{sec:variable-length-lookup}).

\paragraph{Chain Checking by Unit Propagation.} 
Solvers obtain each derived clause by a chain of inferences. Checking
such a chain one resolution step at a time requires every intermediate
resolvent, since each step consumes the result of the previous one. We instead
check chains by reverse unit propagation
(Section~\ref{sec:prelims:proofs-of-unsat}), following the LRUP format in
which solvers record them~\cite{CHH+17, PFB23}. The key observation is that the state
of an RUP check is a set of literals that only grows, by exactly one literal
per step, whereas the state of a resolution chain is a clause that changes at
every step. A set that only grows never has to be written out again. It
suffices to record, for each literal, the step at which it entered the set,
and to let every later use of the literal refer to that step. A lookup
argument verifies each reference, and an ordering constraint ensures that it
points to an earlier step. A chain of any length is thus checked at a cost
proportional to the clauses it uses, and none of its intermediate states ever
appears in the trace (Section~\ref{sec:rup-checking}).

\paragraph{Sharding.} 
Even a trace that
is proportional to the witness can exceed the prover's memory, since solvers often
produce witnesses of many gigabytes. We therefore split the trace into shards,
each covering a contiguous range of derived clauses, and commit to and prove
each shard separately within a configurable memory budget. Shards cannot
simply be proved in isolation, however, because they are not independent: a
clause derived in one shard may be referenced in any later one, so lookups
cross shard boundaries. We use the fact that a lookup argument amounts to
checking that a sum equals zero (Section~\ref{sec:prelims:snarks-from-raps}).
All shards are proved under the same lookup challenges, each exposes its
partial sum, or in the zero-knowledge case, a masked partial sum, and 
the verifier checks that they add up to zero. The result is a sharded certificate 
that consists of one proof per shard.

\paragraph{Machine-Checked Verifier.} 
Witness checking is meant to remove the SAT solver from the trusted
computing base, which is why state-of-the-art checkers are formally
verified~\cite{CHH+17,THM21}. Replacing such a checker with a SNARK verifier
reintroduces a large unverified component, since under-constrained constraint
systems and implementation bugs are a well-documented source of soundness
vulnerabilities in proof systems~\cite{CET+24}. To close this gap, we
implement the verifier of sharded certificates in Lean and prove its soundness
in a machine-checked theorem. The theorem is end-to-end: starting from the
text of the input formula, it covers parsing, the constraint system, and the
implementation of the cryptographic backend. For the certificates of both
\textsc{SnarkUnsat} and \textsc{zk-SnarkUnsat}, it bounds the probability that
the verifier accepts a satisfiable formula at the 128-bit security level.
Moreover, because the executable verifier is compiled from the Lean definition
about which the theorem is stated, the guarantee holds for the code that runs
and not merely for a model of the protocol. As a result, the trusted base of
verification is reduced to the theorem statement, and the Lean compiler and 
runtime (Section~\ref{sec:lean-soundness}). The theorem concerns soundness only. Completeness and zero knowledge are outside its scope.

\paragraph{Recursive Aggregation.}
The sharded certificate, together with its machine-checked verifier, is the
primary output of \textsc{SnarkUnsat}, but it contains one proof per shard,
so its size grows with the witness. Optionally, a recursive prover aggregates
the shard proofs into a single proof and wraps it in an outer zk-SNARK. This
leaves the constraint system unchanged, although the recursive verifier is
not machine-checked. In return it brings two gains. First, the
size of the certificate no longer depends on the
witness. Second, zero knowledge becomes cheap: only the outer proof has to
hide its witness, so the shards are proved at the cost of
\textsc{SnarkUnsat} rather than \textsc{zk-SnarkUnsat}
(Section~\ref{sec:sharding}). A user who needs machine-checked soundness
therefore stops at the sharded certificate, and a user who needs a
constant-size certificate, or zero knowledge for a large witness, enables
recursion.

\section{Design}\label{sec:design}

We now present the design of \textsc{SnarkUnsat}. We detail the
reference witness checker in Section~\ref{sec:reference-checker}, the trace
layout that emulates it in Section~\ref{sec:checker-to-constraints},
variable-length clause lookups in Section~\ref{sec:variable-length-lookup},
RUP chain checking in Section~\ref{sec:rup-checking}, sharding and
recursive aggregation in Section~\ref{sec:sharding}, and the guarantees
of the resulting certificates in Section~\ref{sec:protocol-analysis}.

\subsection{The Reference Checker}\label{sec:reference-checker}

We begin by fixing the witness checker that serves as the specification
for our constraint system. An RUP witness (Section~\ref{sec:prelims:rup}) lists only the derived
clauses, so a checker has to find the RUP chain of each clause itself.
We call an RUP witness that records its chains explicitly an \emph{LRUP witness}.
For a formula $\varphi = C_1 \land \cdots \land C_n$, it is a sequence
$\Pi = (W_{n+1}, \ldots, W_{n+r})$ of \emph{lines}
$$W_j = (C_j, h_{j,1}, \ldots, h_{j,k_j}), \qquad j \in \{n+1, \ldots, n+r\},$$
where $C_j$ is the clause that line $j$ derives and the \emph{hints}
$h_{j,1},\ldots,h_{j,k_j}$ are the identifiers of the clauses of its RUP
chain, in the order of the chain.
Input and derived clauses share one identifier space, so $C_{n+i}$ is
the $i$th derived clause. Algorithm~\ref{alg:plaintext-lrup-check}
checks LRUP witnesses, following~\cite{CHH+17, G08}. It is our reference checker:
we call a witness
\emph{valid} for $\varphi$ if the algorithm accepts it, and every trace that
satisfies our constraint system must encode a valid witness. We write A$k$
for line~$k$ of the algorithm, to keep its lines apart from those of the
witness.

\begin{algorithm}[t]
    \caption{\textsc{Check-LRUP} $(\varphi, W_{n+1}, \ldots, W_{n+r})$}
    \label{alg:plaintext-lrup-check}
    \begin{algorithmic}[1]
        \Require CNF formula $\varphi=C_1\land\cdots\land C_n$ and lines
        $W_j=(C_j,h_{j,1},\ldots,h_{j,k_j})$ for $j=n+1,\ldots,n+r$
          \Ensure \textsc{accept} if and only if the lines form a valid LRUP
        refutation of $\varphi$

        \For{$j=n+1,\ldots,n+r$}
            \State $B \gets \operatorname{set}(C_j)$ \label{alg:line:init}
            \State $\mathit{conflict} \gets \mathsf{false}$
            \For{$i=1,\ldots,k_j$}
                \State \textbf{if} $h_{j,i} \notin \{1,\ldots,j-1\}$ \textbf{then return} \textsc{reject} \label{alg:line:order}
                \State $H \gets \operatorname{set}(C_{h_{j,i}})$ \label{alg:line:fetch}
                \If{$H \subseteq B$} \label{alg:line:conflict}
                    \State $\mathit{conflict} \gets \mathsf{true}$; \textbf{break}
                \ElsIf{$|H \setminus B| = 1$} \label{alg:line:unit}
                    \State $B \gets B \cup \{\neg \ell\}$, where $H \setminus B = \{\ell\}$ \label{alg:line:extend}
                \Else\ \Return \textsc{reject} \label{alg:line:reject}
                \EndIf
            \EndFor
            \State \textbf{if} $\neg \mathit{conflict}$ \textbf{then return} \textsc{reject} \label{alg:line:noconflict}
        \EndFor
        \State \Return \textsc{accept} if $C_{n+r}=\emptyset$, and
        \textsc{reject} otherwise \label{alg:line:final}
    \end{algorithmic}
\end{algorithm}

To check the witness line $W_j$, Algorithm~\ref{alg:plaintext-lrup-check} assumes
that $C_j$ is false and maintains the set $B$ of literals that are false
under this assumption. Initially, $B$ holds the literals of $C_j$
(A\ref{alg:line:init}); in the notation of Section~\ref{sec:prelims:rup},
$B = \{\neg x : x \in \gamma\}$.
The algorithm then replays the hints in order. Each hint must name an input clause
or a clause derived by an earlier line (A\ref{alg:line:order}), and this clause
is retrieved in full (A\ref{alg:line:fetch}). There are three cases. If all
literals of the clause are in $B$, the clause is falsified,
which refutes the assumption and completes the chain (A\ref{alg:line:conflict}).
If exactly one literal $\ell$ is outside $B$, we call the clause a
\emph{unit clause} and $\ell$ its \emph{unit}: the clause can be
satisfied only by making $\ell$ true, so $\neg\ell$ is false and joins $B$
(A\ref{alg:line:extend}). Otherwise, the hint is neither
falsified nor unit, and the witness is rejected (A\ref{alg:line:reject}).
The witness is also rejected if a chain ends without a conflict
(A\ref{alg:line:noconflict}).
Finally, the witness is accepted only if the last derived clause, $C_{n+r}$,
is the empty clause (A\ref{alg:line:final}).
A valid witness shows that $\varphi$ is unsatisfiable: by the argument
of Section~\ref{sec:prelims:rup}, every line that passes the check derives a
clause that $\varphi$ implies, and the last of these clauses is empty.

\usetikzlibrary{matrix,fit,backgrounds,arrows.meta,calc}
\begin{figure*}[t]
  \centering
  \begin{tikzpicture}[
      font=\footnotesize,
      >={Stealth[length=1.7mm,width=1.4mm]},
      trtable/.style={
        matrix of math nodes, ampersand replacement=\&,
        inner sep=0pt, row sep=0pt, column sep=0pt,
        nodes={anchor=base, inner xsep=1pt, inner ysep=.7pt,
               text height=1.6ex, text depth=.5ex, minimum width=5.5mm},
      },
      trhead/.style={row 1/.style={nodes={font=\scriptsize}}},
      trtitle/.style={font=\footnotesize, anchor=south west, inner sep=0pt},
      trrule/.style={line width=.5pt},
      trthin/.style={line width=.3pt, black!30},
      trdash/.style={line width=.4pt, black!60, densely dashed},
      trclause/.style={fill=blue!13, rounded corners=1pt, inner sep=0pt},
      trmember/.style={fill=orange!24, rounded corners=1pt, inner sep=0pt},
      trclausearrow/.style={->, line width=.6pt, draw=blue!60!black},
      trmemberarrow/.style={->, line width=.6pt, draw=orange!75!black, densely dashed},
      trtag/.style={circle, draw=black!70, solid, line width=.4pt, fill=white,
                  text=black, font=\scriptsize, inner sep=.8pt, minimum size=3.2mm},
    ]

    \matrix (W) [trtable, trhead, anchor=north west,
                 column 2/.style={nodes={minimum width=26mm}},
                 column 3/.style={nodes={minimum width=12.5mm}}] at (0,0) {
      \mbox{id} \& \mbox{clause} \& \mbox{hints} \\
      1 \& x_{1} \lor x_{2} \lor x_{3} \&         \\
      2 \& x_{1} \lor \lnot x_{2}           \&         \\
      3 \& \lnot x_{3} \lor x_{1}           \&         \\
      4 \& \lnot x_{1} \lor x_{2}           \&         \\
      5 \& \lnot x_{1} \lor \lnot x_{2}           \&         \\
      6 \& x_{1}                     \& 2,\,3,\,1 \\
      7 \& \bot                     \& 6,\,4,\,5 \\
    };
    \draw[trrule] (W.west |- W-1-1.south) -- (W.east |- W-1-1.south);
    \draw[trdash] (W.west |- W-6-1.south) -- (W.east |- W-6-1.south);
    \node[trtitle] at ([yshift=1.2mm]W.north west) {(a) Formula and LRUP witness};

    \matrix (I) [trtable, trhead, anchor=north west,
                 column 3/.style={nodes={minimum width=7.5mm}},
                 column 4/.style={nodes={minimum width=9mm}}] at (5.6,0) {
      \mathsf{id} \& \mathsf{pos} \& \mathsf{lit} \& \mathsf{last} \\
      1 \& 1 \& x_{1} \& 0 \\
      1 \& 2 \& x_{2} \& 0 \\
      1 \& 3 \& x_{3} \& 1 \\
      2 \& 1 \& x_{1} \& 0 \\
      2 \& 2 \& \lnot x_{2} \& 1 \\
      3 \& 1 \& \lnot x_{3} \& 0 \\
      3 \& 2 \& x_{1} \& 1 \\
      4 \& 1 \& \lnot x_{1} \& 0 \\
      4 \& 2 \& x_{2} \& 1 \\
      5 \& 1 \& \lnot x_{1} \& 0 \\
      5 \& 2 \& \lnot x_{2} \& 1 \\
    };
    \draw[trrule] (I.west |- I-1-1.south) -- (I.east |- I-1-1.south);
    \foreach \r in {4,6,8,10}
      \draw[trthin] (I.west |- I-\r-1.south) -- (I.east |- I-\r-1.south);
    \node[trtitle] at ([yshift=1.2mm]I.north west) {(c) $T_{\mathsf{Input}}$};

    \matrix (H) [trtable, trhead, anchor=north west,
                 column 3/.style={nodes={minimum width=7.5mm}},
                 column 6/.style={nodes={minimum width=7mm}},
                 column 7/.style={nodes={minimum width=9.5mm}}] at (10.35,0) {
      \mathsf{h} \& \mathsf{pos} \& \mathsf{lit} \& \mathsf{last} \& \mathsf{line} \& \mathsf{hidx} \& \mathsf{is\_unit} \& \mathsf{s_u} \\
      2 \& 1 \& x_{1} \& 0 \& 6 \& 1 \& 0 \& 0 \\
      2 \& 2 \& \lnot x_{2} \& 1 \& 6 \& 1 \& 1 \& \cdot \\
      3 \& 1 \& \lnot x_{3} \& 0 \& 6 \& 2 \& 1 \& \cdot \\
      3 \& 2 \& x_{1} \& 1 \& 6 \& 2 \& 0 \& 0 \\
      6 \& 1 \& x_{1} \& 1 \& 7 \& 1 \& 1 \& \cdot \\
      4 \& 1 \& \lnot x_{1} \& 0 \& 7 \& 2 \& 0 \& 1 \\
      4 \& 2 \& x_{2} \& 1 \& 7 \& 2 \& 1 \& \cdot \\
    };
    \draw[trrule] (H.west |- H-1-1.south) -- (H.east |- H-1-1.south);
    \foreach \r in {3,6}
      \draw[trthin] (H.west |- H-\r-1.south) -- (H.east |- H-\r-1.south);
    \draw[trdash] (H.west |- H-5-1.south) -- (H.east |- H-5-1.south);
    \draw[trthin] (H-1-4.north east) -- (H-1-4.north east |- H.south);
    \node[trtitle] at ([yshift=1.2mm]H.north west) {(e) $T_{\mathsf{Hint}}$};

    \matrix (C) [trtable, trhead, anchor=north west,
                 column 3/.style={nodes={minimum width=7.5mm}}]
      at ([yshift=-5mm]H.south west) {
      \mathsf{h} \& \mathsf{pos} \& \mathsf{lit} \& \mathsf{last} \& \mathsf{line} \& \mathsf{s_u} \\
      1 \& 1 \& x_{1} \& 0 \& 6 \& 0 \\
      1 \& 2 \& x_{2} \& 0 \& 6 \& 1 \\
      1 \& 3 \& x_{3} \& 1 \& 6 \& 2 \\
      5 \& 1 \& \lnot x_{1} \& 0 \& 7 \& 1 \\
      5 \& 2 \& \lnot x_{2} \& 1 \& 7 \& 2 \\
    };
    \draw[trrule] (C.west |- C-1-1.south) -- (C.east |- C-1-1.south);
    \draw[trdash] (C.west |- C-4-1.south) -- (C.east |- C-4-1.south);
    \draw[trthin] (C-1-4.north east) -- (C-1-4.north east |- C.south);
    \node[trtitle] at ([yshift=1.2mm]C.north west) {(f) $T_{\mathsf{Conflict}}$};

    \matrix (D) [trtable, anchor=south west,
                 column 3/.style={nodes={minimum width=7.5mm}},
                 column 4/.style={nodes={minimum width=9mm}}]
      at (I.west |- C.south) {
      6 \& 1 \& x_{1} \& 1 \\
    };
    \draw[trrule] (D.north west) -- (D.north east);
    \node[trtitle] at ([yshift=1.2mm]D.north west) {(d) $T_{\mathsf{Derived}}$};

    \matrix (B) [trtable, trhead, anchor=south west,
                 column 1/.style={nodes={minimum width=12mm, font=\scriptsize}},
                 column 2/.style={nodes={minimum width=17.5mm}},
                 column 3/.style={nodes={minimum width=14.5mm}}]
      at (W.west |- C.south) {
                       \& \mbox{line 6}            \& \mbox{line 7} \\
      \mbox{start}     \& x_{1}                     \& \emptyset \\
      \mbox{hint 1}    \& x_{1},\, x_{2}             \& \lnot x_{1} \\
      \mbox{hint 2}    \& x_{1},\, x_{2},\, x_{3}     \& \lnot x_{1},\, \lnot x_{2} \\
      \mbox{last hint} \& C_1 \subseteq B          \& C_5 \subseteq B \\
    };
    \draw[trrule] (B.west |- B-1-2.south) -- (B.east |- B-1-2.south);
    \node[trtitle] at ([yshift=1.2mm]B.north west) {(b) The set $B$ after each hint};

    \begin{scope}[on background layer]
      \node[trclause, fit=(I-5-1)(I-6-4)] (Icp) {};
      \node[trclause, fit=(H-2-1)(H-3-4)] (Hcp) {};
      \node[trmember, fit=(D-1-1)(D-1-4)] (Dm) {};
      \node[trmember, fit=(H-5-1)(H-5-8)] (Hm) {};
      \node[trmember, fit=(H-8-1)(H-8-8)] (Hu) {};
      \node[trmember, fit=(C-6-1)(C-6-6)] (Cm) {};
    \end{scope}

    \draw[trclausearrow] (Icp.east) to[out=0, in=180] node[trtag, pos=.5] {1} (Hcp.west);
    \draw[trmemberarrow] (Dm.east) to[out=0, in=180] node[trtag, pos=.5] {2} (Hm.west);
    \draw[trmemberarrow, rounded corners=3pt] ([xshift=-8mm]Hu.south east) |- node[trtag, pos=.3] {3} (Cm.east);

    \node[anchor=north, inner sep=0pt, font=\scriptsize]
      at ($(I.west |- C.south)!.5!(H.east |- C.south) + (0,-1.8mm)$) {%
      \tikz[baseline=-.6ex]{\draw[trclausearrow] (0,0) -- (6mm,0);}\; clause bus
      \qquad\quad
      \tikz[baseline=-.6ex]{\draw[trmemberarrow] (0,0) -- (6mm,0);}\; membership bus};
  \end{tikzpicture}
  \caption{The running example and its trace. (a)~Formula and LRUP
    witness. (b)~The set $B$ during the run of
    Algorithm~\ref{alg:plaintext-lrup-check}. (c)--(f)~A simplified view of the tables; the first four
    columns of (e) and (f) are the clause copy, and dashed rules
    separate witness lines. Arrows lead from the row that provides a tuple to
    the row that consumes it:
    (1)~the first hint of line~6 is a complete copy of $C_2$; (2)~$x_1$
    in the second hint of line~6 is in $B$ as a literal of $C_6$;
    (3)~$\lnot x_2$ in the conflict clause of line~7 is in $B$ as the
    negated unit of the second hint. $T_{\mathsf{Range}}$ is omitted as it simply contains values in a range $[0,b)$ along with their lookup multiplicities.}
  \label{fig:trace-overview}
\end{figure*}

\paragraph{Example.}
We illustrate Algorithm~\ref{alg:plaintext-lrup-check} on the
formula and witness of Figure~\ref{fig:trace-overview}(a), which serve as our
running example throughout this section. The formula has $n=5$ clauses over three variables, and the witness has
$r=2$ lines: line~6 derives $C_6 = (x_1)$ from the hints $2, 3, 1$, and line~7
derives the empty clause from the hints $6, 4, 5$.
Figure~\ref{fig:trace-overview}(b) shows the set $B$ as
Algorithm~\ref{alg:plaintext-lrup-check} processes these 
lines. For line~6, $B$ starts as $\{x_1\}$. The first hint clause,
$C_2 = (x_1 \lor \neg x_2)$, has only $\neg x_2$ outside $B$, so it is unit and
$x_2$ joins $B$. The second, $C_3 = (\neg x_3 \lor x_1)$, adds $x_3$ in the same
way, after which every literal of the last hint clause,
$C_1 = (x_1 \lor x_2 \lor x_3)$, is in $B$, establishing a conflict. For line~7, $B$ starts
empty. Its first hint clause is $C_6$, the clause that line~6 derived, which adds
$\neg x_1$; $C_4 = (\neg x_1 \lor x_2)$ then adds $\neg x_2$, and
$C_5 = (\neg x_1 \lor \neg x_2)$ is the conflict. Every hint names a clause with a smaller identifier
than its line, both chains end in a conflict, and the last derived clause $C_7$ is
empty, so the algorithm accepts.

\paragraph{Witness formats.}
LRUP is the RUP fragment of LRAT~\cite{CHH+17,PFB23}, the format in which
solvers emit their witnesses. LRAT deletion lines only let a checker free
memory and are ignored, and RAT lines are not supported by our design. Resolution witnesses, in contrast, are covered, by a standard
observation~\cite{GN03, G08, PFB23}. Let $\odot$ denote the resolution
operation, so $R \gets D \odot E$ assigns to $R$ a resolvent of $D$ and $E$.
A resolution chain $C'_1, \dots, C'_k$ has intermediate resolvents
$R_1 \gets C'_1 \odot C'_2$ and $R_i \gets R_{i-1} \odot C'_{i+1}$ for
$2 \le i \le k-1$, and it derives a clause $C$ if its final resolvent
$R_{k-1}$ equals $C$. Reversing the order of its premises yields an RUP chain
for $C$ (Appendix~\ref{appendix:supporting-proofs}), so a resolution witness
given as chains is checked as an LRUP witness of the same size.

\subsection{From Checker to Constraints}\label{sec:checker-to-constraints}
We now arithmetize the reference checker, expressing its acceptance
condition as constraints over an execution trace. Executing
Algorithm~\ref{alg:plaintext-lrup-check} step by step in a constraint system
would require storing the set $B$ after every hint. Since $B$ only grows,
however, it suffices to record when each literal enters it and to check that
every use of the literal comes later. The prover therefore writes the witness, together with a copy of every clause that a hint cites, into a trace, and the constraints check that the algorithm
would accept this witness, without ever storing the set $B$. To do so, our constraint system must enforce four
properties of Algorithm~\ref{alg:plaintext-lrup-check}.

\begin{itemize}
    \item[\textbf{(P1)}] \emph{Complete clauses} (A\ref{alg:line:fetch}). The 
    literals used for a hint $h$ are exactly those of $C_h$. 
    \item[\textbf{(P2)}] \emph{Propagation} (A\ref{alg:line:init},
    A\ref{alg:line:conflict}--A\ref{alg:line:reject}). At the time of processing a hint clause, every literal in it is
    in $B$, except for at most one, the unit. Moreover, $B$ holds only the literals
    of $C_j$ and the negated units of the hints of line~$j$.
    \item[\textbf{(P3)}] \emph{Conflict and termination} (A\ref{alg:line:noconflict},
    A\ref{alg:line:final}). Every chain ends in a falsified clause, and the last derived
    clause is empty.
    \item[\textbf{(P4)}]
    \emph{Order} (A\ref{alg:line:order} and the order of the loop).
    A line cites only earlier clauses,
    and a hint cannot rely on the unit of a later hint.
\end{itemize}
We now describe the trace layout that enforces these properties.

\paragraph{Trace Layout.}
Our system uses five tables in a single batched proof, each with a distinct role in
LRUP verification. $T_{\mathsf{Input}}$ holds the clauses of the input formula and
$T_{\mathsf{Derived}}$ holds the derived clauses. For each RUP chain,
$T_{\mathsf{Hint}}$ holds complete copies of the unit-producing hint clauses and $T_{\mathsf{Conflict}}$ holds
a copy of the final, falsified hint clause in the chain. $T_{\mathsf{Range}}$ holds a range of values that
supports the ordering checks.
All tables except $T_{\mathsf{Range}}$ store one literal per row. Every table has a
fixed number of columns (at most eleven, not counting those of the lookup argument)
and its own power-of-two height. We encode the literal $x_v$ as the field element $v$ and
$\neg x_v$ as $-v$, so negating a literal is negation in $\F$. $0$ is not a literal.
Figure~\ref{fig:trace-overview}(c)--(f) shows these tables for our running example.

Local constraints enforce the internal consistency of each table, and three
lookup buses relate the contents of different tables. The \emph{clause bus} carries the
literals of every clause with their positions and an end-of-clause flag,
from $T_{\mathsf{Input}}$ and $T_{\mathsf{Derived}}$ to the copies in
$T_{\mathsf{Hint}}$ and $T_{\mathsf{Conflict}}$. The
\emph{membership bus} carries the elements of the sets $B$,
from the rows that add a literal to $B$ to the rows that rely on it. The
\emph{range bus}
carries the values of $T_{\mathsf{Range}}$ to rows where ordering checks are performed.
A row that provides a tuple to a bus also records how many times that tuple is
consumed, in a multiplicity column that the prover fills. Together, these constraints
ensure that every satisfying
execution trace encodes a valid witness (Section~\ref{sec:protocol-analysis}).

\subsection{Looking Up Variable-Length Clauses}
\label{sec:variable-length-lookup}

We begin with (P1), which requires every hint to use its clause in
full. To avoid padding clauses to the maximum clause width, we represent every clause by
listing its literals in a fixed order, one per row. Thus, a clause
$C_i = (\ell_1,\ldots,\ell_t)$ %
occupies exactly $t$ consecutive rows. The challenge now is ensuring that when a clause 
is cited as a hint, the rows placed in the citing table form a complete copy of
that input or derived clause, even though a lookup argument matches
only one row at a time.

\paragraph{Clause encoding.} Each row in $T_{\mathsf{Input}}$ and $T_{\mathsf{Derived}}$ contains the tuple
$(\mathsf{id},\mathsf{pos},\mathsf{lit},\mathsf{last})$, %
where $\mathsf{id}$ is the clause identifier, $\mathsf{pos}$ is the position of the literal 
within the clause, $\mathsf{lit}$ is the literal, and $\mathsf{last}$ is a flag that 
marks the last literal in the clause. Both tables have the same structure. After a
row with $\mathsf{last}=0$, $\mathsf{id}$ stays the same and $\mathsf{pos}$
increases by one; after a row with $\mathsf{last}=1$, $\mathsf{id}$ increases
by one and $\mathsf{pos}$ returns to $1$. Each table starts with
$\mathsf{pos}=1$, and with $\mathsf{id}=1$ in $T_{\mathsf{Input}}$ and
$\mathsf{id}=n+1$ in $T_{\mathsf{Derived}}$. Consequently, each
identifier names exactly one clause, and $\mathsf{last}=1$ exactly on the row holding
the final position of that clause.
Local constraints enforce this structure on $T_{\mathsf{Derived}}$. For
$T_{\mathsf{Input}}$, it holds by construction when the formula is public, since the
verifier derives the rows from the formula. When the formula is private, the prover
commits to these rows and local constraints enforce the structure on them as well.

\paragraph{Looking up clauses.} When a clause with identifier $h$ is used as a hint, its literals are copied into 
consecutive rows of $T_{\mathsf{Hint}}$ or $T_{\mathsf{Conflict}}$
(arrow~1 in Figure~\ref{fig:trace-overview}). Each copied row looks up the tuple
$(h,\mathsf{pos},\mathsf{lit},\mathsf{last})$ on the clause bus, to which the
rows of $T_{\mathsf{Input}}$ and $T_{\mathsf{Derived}}$ provide their tuples;
here $\mathsf{last}$ marks the final row of the copy. The lookup ensures that
every copied row is a row of $C_h$, but not that every row of $C_h$ is copied.
Local constraints on the copy therefore keep $h$ constant, require
$\mathsf{pos}=1$ on its first row, and require $\mathsf{pos}$ to increase by
one on every further row, until a row with $\mathsf{last}=1$ ends the copy.
Since the lookup matches such a row only with the last row of $C_h$, at
position $|C_h|$, the copy contains positions $1,\ldots,|C_h|$ of $C_h$ in
order. Hence, every copy is a complete and true copy of the clause with
identifier $h$, in space proportional to its actual number of literals.

\subsection{Checking RUP Chains} \label{sec:rup-checking}

We now turn to (P2), which requires every literal of a hint, except its
unit, to be in $B$ when the hint is processed. Since the trace never stores
$B$, it instead records the step at which each literal enters $B$, and every
row that relies on a literal names that step. Consider a line $j$
that derives the clause $C_j$ from the hints
$h_{j,1},\ldots,h_{j,k_j}$, %
where $h_{j,k_j}$ names the final conflict clause. The unit-producing hint clauses
$C_{h_{j,1}},\ldots,C_{h_{j,k_j-1}}$ %
are copied consecutively into $T_{\mathsf{Hint}}$. Besides the clause copy, each
row stores the line $j$ and its hint index
$\mathsf{hidx}=1,\ldots,k_j-1$ %
within the RUP chain. In the running example, line~6 has
the hints $2, 3, 1$, so $T_{\mathsf{Hint}}$ holds copies of $C_2$ and $C_3$ with
$\mathsf{hidx}=1$ and $\mathsf{hidx}=2$, respectively (Figure~\ref{fig:trace-overview}(e)). By
Section~\ref{sec:variable-length-lookup}, each of these copies is a complete
copy of an input or derived clause.

\paragraph{Adding literals to $B$.} Within each hint copy, exactly one row is
the unit, marked by a Boolean flag $\mathsf{is\_unit}$. An additional column
holds the running sum of the $\mathsf{is\_unit}$ flags within the copy. Local
constraints reset this sum only at a clause boundary and require it to be $1$
on the last row of the copy. If the unit row of the $i^{\text{th}}$ hint holds
the literal $u_i$, then processing the hint adds $\neg u_i$ to $B$, and the
membership bus carries these additions. Each literal $\ell$ of the derived clause $C_j$ provides the tuple
$(j,0,\ell)$, %
for the literals of the initial set $B$, and the unit row of the
$i^{\text{th}}$ hint provides
$(j,i,-u_i)$, %
for the literal that this hint adds to $B$. For line~6 of the running example, the row of $T_{\mathsf{Derived}}$ provides
$(6,0,x_1)$, and the two unit rows in $T_{\mathsf{Hint}}$ provide $(6,1,x_2)$ and $(6,2,x_3)$.

\paragraph{Looking up literals in $B$.} The remaining literals of the
$i^{\text{th}}$ hint must already be in $B$ when the hint is processed, and
not be added to $B$ later in the chain. Each
non-unit row of a hint, holding a literal $\ell$, therefore carries an index
$\mathsf{s_u}$ that names the step at which $\ell$ entered $B$, and looks up
the tuple $(j,\mathsf{s_u},\ell)$ %
on the membership bus. If $\mathsf{s_u}=0$, the lookup is matched by a literal of
$C_j$ (arrow~2 in Figure~\ref{fig:trace-overview}); if $\mathsf{s_u}=t>0$, it is
matched by the unit row of the $t^{\text{th}}$ hint. The lookup ensures that
$\ell$ enters $B$ at step $\mathsf{s_u}$, but not that this step comes before
the hint. Certifying that it does, as (P4) requires, reduces to checking
$\mathsf{s_u} < \mathsf{hidx}$ (Section~\ref{sec:ordering}). In line~7 of our running example, the non-unit row of the second
hint holds $\neg x_1$ with $\mathsf{s_u}=1$ and looks up $(7,1,\neg x_1)$, which the
unit row of the first hint provides because its unit is $x_1$. Here
$\mathsf{s_u}=1<\mathsf{hidx}=2$, so the second hint relies only on the unit of the
first.

\subsubsection{Checking Conflicts and Termination}
\label{sec:conflict-termination}

We continue with (P3), which requires the final hint clause $C_{h_{j,k_j}}$
of line $j$ to be falsified by the set $B$ obtained after the preceding
unit-producing hints, that is, all of its literals to be in $B$. We store
a copy of this clause in $T_{\mathsf{Conflict}}$, and the clause lookup of
Section~\ref{sec:variable-length-lookup} ensures that the copy is complete.
Each row of the copy, holding a literal $\ell$, carries an index $\mathsf{s_u}$ and looks up
the tuple $(j,\mathsf{s_u},\ell)$ %
on the membership bus, exactly as a non-unit row of $T_{\mathsf{Hint}}$ does
(arrow~3 in Figure~\ref{fig:trace-overview}). Since
Algorithm~\ref{alg:plaintext-lrup-check} checks the conflict clause after all
$k_j-1$ unit-producing hints have been processed, $\mathsf{s_u}$ may name any unit
of the chain. Hence, a successful lookup on every row of the conflict copy
establishes that every literal of the clause is in the final set $B$, and
therefore that the clause is falsified.

The lookup ensures that every conflict copy is falsified, but not that every
line has one. Local constraints on $T_{\mathsf{Conflict}}$ therefore keep the
$\mathsf{line}$ column constant within a copy, increase it by one at every
clause boundary, and make it range from the first derived identifier to the
last, so that there is exactly one conflict copy for each derived line.

\paragraph{Termination.} Finally, the witness must end by deriving the empty 
clause. Since a clause occupies one row per literal, the empty clause has 
no rows in $T_{\mathsf{Derived}}$. We therefore require $T_{\mathsf{Derived}}$ 
to end at the clause immediately preceding the final derived line, while $T_{\mathsf{Hint}}$ 
and $T_{\mathsf{Conflict}}$ contain the RUP chain of the final line. The 
final line thus has a valid RUP chain but no literals in its derived clause, that is, 
its initial set $B$ is empty, and so the last derived clause is $\bot$.

\subsubsection{Enforcing Ordering Constraints}
\label{sec:ordering}

Two ordering checks remain for (P4): a hint may rely only on the units of
earlier hints, and a line may cite only earlier clauses. Both reduce to
lookups in the range table $T_{\mathsf{Range}}$, which contains all values in
$[0,b)$.

First, every non-unit row of a hint must satisfy
$\mathsf{s_u} < \mathsf{hidx}$. We enforce this by looking up
$\mathsf{hidx}-1-\mathsf{s_u}$ %
in $T_{\mathsf{Range}}$. Since $b$ is far smaller than $|\F|$, a negative
difference wraps around in the field and falls outside the range. In return, a chain may have at most $b$
unit-producing hints.

Second, every hint identifier $\mathsf{h}$ cited by line $j$ must satisfy
$\mathsf{h}<j$. To achieve this, we enforce
$j-1-\mathsf{h} = v_0 + b \cdot v_1$ %
for some $v_0, v_1 \in [0, b)$. The right-hand side is below $b^2$, and we
choose $b$ such that $b^2$ exceeds every identifier of a practical witness
and is far smaller than $|\F|$, so the equation cannot be satisfied by
wrap-around. The check is made once per clause copy: the
copy looks up both $v_1$ and the expression $j-1-\mathsf{h}-b\cdot v_1$ in
$T_{\mathsf{Range}}$. Together with the consecutive identifiers in $T_{\mathsf{Input}}$ and
$T_{\mathsf{Derived}}$, this ensures that every hint refers either to an input clause or
to a clause derived strictly earlier in the witness.

\subsection{Sharding and Recursive Aggregation} \label{sec:sharding}

The constraints above keep the trace proportional to the solver-produced
witness, but the witness itself can be extremely large: a solver can produce one that is
tens of gigabytes within an hour, and proving such a trace at once exceeds
the memory of even a large machine (Section~\ref{sec:eval:scalability}). To
certify a witness of any size within a fixed memory budget, we split the
trace into $K$ shards that are committed and proved one at a time, and
optionally compress the resulting $K$ proofs into one.

\paragraph{Sharding.} 
Each shard covers a contiguous range of witness lines together with
their hint and conflict copies, so no RUP chain is split between two shards. 
The local constraints apply within each shard, but the buses cannot balance within a single shard because a clause derived
in one shard may be cited in another. All shards therefore share the same
lookup challenges: the prover first commits to the main trace of every shard,
holding one shard in memory at a time, derives the challenges from all of
these commitments, and then proves each shard under them. In \textsc{SnarkUnsat}, each shard exposes
the range of witness lines that it proves and the final sums of its lookups. The verifier
checks that the ranges of witness lines in the shards are contiguous and that the lookup sums of all
shards add to zero.

\paragraph{Sharding in zero knowledge.} Sharding changes in two ways for \textsc{zk-SnarkUnsat}. First,
since the height of the shard and the range of witness lines it checks would reveal 
the density of witness lines, shards are split such that each table is 
padded to one height in all shards. These public heights are used to determine the 
first derived clause identifier of every shard by using the shard height as an upper bound for the number of derived lines within the shard. The prover renumbers 
its derived clauses into the resulting ranges. Now, the prover remains free to split
the witness to account for its memory budget. Second, the lookup 
sums that a shard exposes are functions of the witness. Each table
therefore adds a secret random offset to its sum. The offsets are committed
with the main traces and add to zero over all shards, so
the verifier's check on the sums is unchanged while each exposed sum is masked.

\paragraph{Recursive aggregation.} Two costs remain. (i), A sharded
certificate holds $K$ proofs, so its size grows with the witness. (ii), Hiding is 
expensive in STARK-based SNARKs, and sharding with zero knowledge pays this cost across all
shards (Section~\ref{sec:eval:scalability}). To overcome this, we adopt 
a standard trick from zkVMs\footnote{\url{https://docs.succinct.xyz/docs/sp1/hypercube/recursion}}. We recursively aggregate the proofs of a sharded \textsc{SnarkUnsat} 
certificate in a tree-like manner and prove the root of this tree in zero knowledge. 
The cost of hiding is thus paid once, on a proof whose size does not 
depend on the witness.

\subsection{Protocol Guarantees}\label{sec:protocol-analysis}

\textsc{SnarkUnsat} is an argument for unsatisfiability. Let
$\mathcal{R} = \{(\varphi;\, \Pi) : \textsc{Check-LRUP}(\varphi, \Pi)
\text{ accepts}\}$. A formula has a witness in $\mathcal{R}$ if and only if it
is unsatisfiable (Section~\ref{sec:reference-checker}). Since LRUP witnesses can be exponentially large in the size
of the input formula, our verifier enforces a fixed upper bound on the 
witness size. This restriction affects completeness but preserves 
soundness. We state the soundness theorem for the verifier, 
with concrete parameters and a concrete bound (Parameters can be found in Appendix~\ref{appendix:soundness-and-parameters}).

\paragraph{Preconditions.}
Our design requires a normalized witness for completeness: (i)~identifiers are
$1, \ldots, n$ for the input clauses and $n{+}1, \ldots, n{+}r$ for the derived lines;
(ii)~no input clause is empty, and only the last line derives $\bot$;
(iii)~every chain ends at its first falsified hint, and (iv)~every chain has between one and $b$
unit-producing hints. We note that any LRUP witness can be represented in the 
normalized form, and that the normalized witness is still accepted by Algorithm~\ref{alg:plaintext-lrup-check}. 
The zero-knowledge prover transforms the identifiers to be as stated in Section~\ref{sec:sharding}.

\subsubsection{Machine-Checked Verifier Soundness}\label{sec:lean-soundness}

Our Lean verifier $\mathcal{V}$ takes an untrusted certificate together with
either the DIMACS text of an input formula $\varphi$ or a commitment
$\mathsf{com}(\varphi)$ to it, and outputs accept or reject. Given the text,
$\mathcal{V}$ parses it, computes the formula commitment, and checks the
certificate against that commitment. We prove in Lean that $\mathcal{V}$ is
adaptively sound; we state the public formula theorem below and the committed
formula theorem in Appendix~\ref{appendix:soundness-and-parameters}
(Theorem~\ref{thm:verifier-soundness-committed}). The
proofs model Poseidon2~\cite{GKS23} as a random permutation and use only
proven unique-decoding bounds for FRI.

\begin{theorem}[Adaptive soundness, public formula]\label{thm:verifier-soundness}
Let $\mathcal{A}$ be any algorithm that queries a permutation $\pi$ of
$\F_p^{12}$ (where $\F_p$ is the Goldilocks field, $p=2^{64}-2^{32} + 1$) and its inverse and outputs a string $\mathsf{str}$ and a certificate
$c$, and let $T$ bound the permutation queries of $\mathcal{A}$ and
$\mathcal{V}$ together on every execution. Then, for uniform $\pi$, the
probability that $\mathcal{V}^{\pi}(\mathsf{str}, c)$ accepts while $\mathsf{str}$ does not
parse to an unsatisfiable formula is at most $T/2^{128}$.
\end{theorem}

The proof has two parts, both machine-checked in Lean. The first is the
soundness of the constraint system: every trace that satisfies the constraints
of Sections~\ref{sec:variable-length-lookup}--\ref{sec:sharding} encodes a
witness that \textsc{Check-LRUP} accepts.
The second shows that, except with the stated soundness error, an accepted
certificate implies such a trace and therefore establishes formula unsatisfiability. 
The proof depends only on Lean's three standard axioms.\footnote{Developed with the assistance of Anthropic's Claude models and
Tex2Lean (\url{https://www.tex2lean.com/}).} The trusted base is thus the theorem statement and Lean's compiler and runtime.
Completeness, knowledge soundness and zero knowledge are not
machine-checked. We validate completeness empirically: the Lean 
verifier accepts every sharded certificate that we produce 
in our evaluation (Section~\ref{sec:eval}). The machine-checked soundness guarantee already meets the requirement
of our threat model: bounding the probability that a malicious prover
successfully certifies a satisfiable formula. Therefore, we do not 
provide a machine-checked proof of the knowledge soundness of our protocol. Finally, establishing machine-checked zero knowledge for the deployed system would require formally verifying the prover implementation. This is impractical due to the compute demands on the prover 
and the current inefficiency of compiled Lean programs.

\subsubsection{Zero-Knowledge Variant}\label{sec:zk-variant}

\paragraph{Private formula.}
\textsc{zk-SnarkUnsat} commits to all tables with a hiding FRI
commitment. Its statement is $\mathsf{com}(\varphi)$, the root of
the commitment to the rows of $T_{\mathsf{Input}}$, instead of $\varphi$, with local constraints 
enforcing the clause structure on $T_{\mathsf{Input}}$. Since 
the number of input clauses $n$ is hidden, an \emph{anchor bus} carries 
$n{+}1$ from the last non-padded row of $T_{\mathsf{Input}}$ to the first rows of 
$T_{\mathsf{Derived}}$, $T_{\mathsf{Hint}}$ and $T_{\mathsf{Conflict}}$.

\paragraph{Guarantees.}
Theorem~\ref{thm:verifier-soundness} is also machine-checked for the
zero-knowledge verifier: if $\mathcal{A}$ outputs an opening $o$ of $\mathsf{com}(\varphi)$
and a certificate $c$, the verifier accepts $(\mathsf{com}(\varphi), c)$ while $o$ does not
open to an unsatisfiable formula with probability at most $T/2^{128}$. Recursive aggregation
is outside both theorems, and its security rests on a commonly accepted heuristic\footnote{\url{https://docs.succinct.xyz/docs/sp1/security/security-model}}.

\paragraph{Leakage.} 
We note that a certificate still reveals some size information: the padded height
of $T_{\mathsf{Input}}$, the number of shards, and one padded height for each
of $T_{\mathsf{Derived}}$, $T_{\mathsf{Hint}}$ and $T_{\mathsf{Conflict}}$,
common to all shards. It reveals neither the number of clauses nor where the
witness is split (Section~\ref{sec:sharding}).

\section{Evaluation} \label{sec:eval}

The goal of our evaluation is to assess whether \textsc{SnarkUnsat} and
\textsc{zk-SnarkUnsat} scale to the witnesses that modern SAT solvers produce.
We run both systems on the SAT Competition 2025 benchmarks~\cite{SATCompetition2025}, the standard suite
for evaluating SAT solvers, and compare them against ZK-ProVer, the closest
prior system. We first examine the prover: how its time and memory compare to
ZK-ProVer, how they grow with the witness, and whether sharding and recursion
extend certification to every witness under a fixed memory budget
(Section~\ref{sec:eval:scalability}). We then measure how large the
certificates are and how long they take to verify
(Section~\ref{sec:eval:verification}).
We show that, even without sharding, \textsc{zk-SnarkUnsat} certifies
56 witnesses where ZK-ProVer certifies 19, that sharding bounds the memory of
the prover, and that our systems certify all 148 witnesses within
10{,}000\,s. We now
briefly describe the experimental setup before discussing the results in
detail.

\paragraph{Implementation.}\label{sec:eval:setup}
We implement the provers of \textsc{SnarkUnsat} and
\textsc{zk-SnarkUnsat} in Rust on top of
Plonky3~\cite{Plonky3}, and
the verifier of sharded certificates in Lean 4.35~\cite{MU21}. Recursive
aggregation builds on Plonky3-recursion~\cite{P3Recursion}. 
Our
implementation and Lean proofs are available as open source \footnote{\url{https://github.com/pps-lab/snarkunsat}}.
For all experiments, we use cluster nodes equipped with two 96-core AMD EPYC 9655 processors running
at a 2.6\,GHz base frequency, with 749\,GiB of
memory per node.

\paragraph{Benchmarks.}
We evaluate on the SAT Competition 2025 benchmark
suite, which
represents the frontier of instances that modern SAT solvers can solve.
Querying the SAT Competition benchmark database\footnote{\url{https://satcompetition.github.io/2025/index.html}} for unsatisfiable main-track
instances yields 170 CNF formulas. We solve each formula with CaDiCaL v2.1.3
\cite{BFF+24} under a 3{,}600\,s timeout, enabling UNSAT witness production via
the \texttt{-{}-lrat} flag.
CaDiCaL returns non-trivial LRUP witnesses for 148 instances.\footnote{CaDiCaL
solved 150 instances, but two of them contain an empty clause in the input
formula, making their witnesses trivial. We exclude these instances from our
evaluation.} We preprocess each witness into the form that our provers take as
input: we trim unused clause derivations with lrat-trim~\cite{PFB23}, remove
all deletion lines, eliminate derived clauses that have only a single hint, and
re-index the remaining clauses accordingly. These preprocessing steps succeed
on all 148 witnesses, which have between 31{,}631 and 9.7 billion literals as measured on the x-axis of Figure~\ref{fig:sat25-analysis}.

\paragraph{Baseline.}
We compare against ZK-ProVer, the closest
prior system. To
run ZK-ProVer, we convert the 148 LRUP witnesses into the resolution format
that it requires: we reverse the
hint order of each LRUP line, which yields a resolution chain~\cite{PFB23}, and
unfold the chain into single resolution steps
(Section~\ref{sec:unfolding-and-padding-overhead}). We limit unfolding to one
hour per instance. Unfolding completes within this limit for 118 of the 148
witnesses; for the remaining 30, the output streamed before the timeout already
amounts to between 143\,GB and 339\,GB per witness, and we count these
witnesses as not certified by ZK-ProVer.

We run two versions of ZK-ProVer on the 118 unfolded witnesses: the original
implementation and our port to the Plonky3 version used by
\textsc{zk-SnarkUnsat}, which also adopts an updated lookup argument. The
original version certifies 16 witnesses, whereas the ported version certifies
19 and uses approximately 50\% of the original's memory on every witness
certified by both versions, because the port reduces the size of the evaluation
domain. We therefore use the
ported version as the baseline and run it with its
default parameters. These include 20 FRI queries at rate 1/8 where our systems use
256 at rate 1/2, which favors the baseline in
certificate size and verification time (Section~\ref{sec:eval:verification}).

\paragraph{Metrics.}
A witness counts as certified if the prover outputs a certificate under a
700\,GiB virtual memory limit and a time limit of 5{,}000\,s with AVX acceleration 
enabled and using 64 threads. We report the wall-clock time and peak memory of the 
prover, excluding solving, witness preprocessing and, for ZK-ProVer, unfolding, as well as
certificate size and verification time. We measure witness size by
$N_{\mathrm{lit}}$, the number of literals in the unpadded chained witness (the
quantity on the x-axes of Figure~\ref{fig:sat25-analysis}). Every shard
contains the range table $T_{\mathsf{Range}}$, whose $2^{20}$ rows do not
depend on the witness. We call its fixed cost, which dominates for small
witnesses, the $T_{\mathsf{Range}}$ floor.

\subsection{Prover Performance}\label{sec:eval:zk-prover}\label{sec:eval:scalability}

\paragraph{Comparison to ZK-ProVer.}
We first compare ZK-ProVer with
\textsc{zk-SnarkUnsat} restricted to a single shard, which isolates the effect
of the witness representation from that of sharding. ZK-ProVer certifies 19 of
the 148 witnesses: 30 do not finish unfolding, 95 exceed the memory limit, and
4 exceed the largest trace length that the 2-adicity of its field supports 
($2^{27}$ for $\F_q$ with $q=2^{31}-2^{27}+1$). Single-shard \textsc{zk-SnarkUnsat} 
certifies these 19 and 37 more; the remaining 92 exceed the memory limit and require sharding.

\begin{figure}
    \centering
    \input{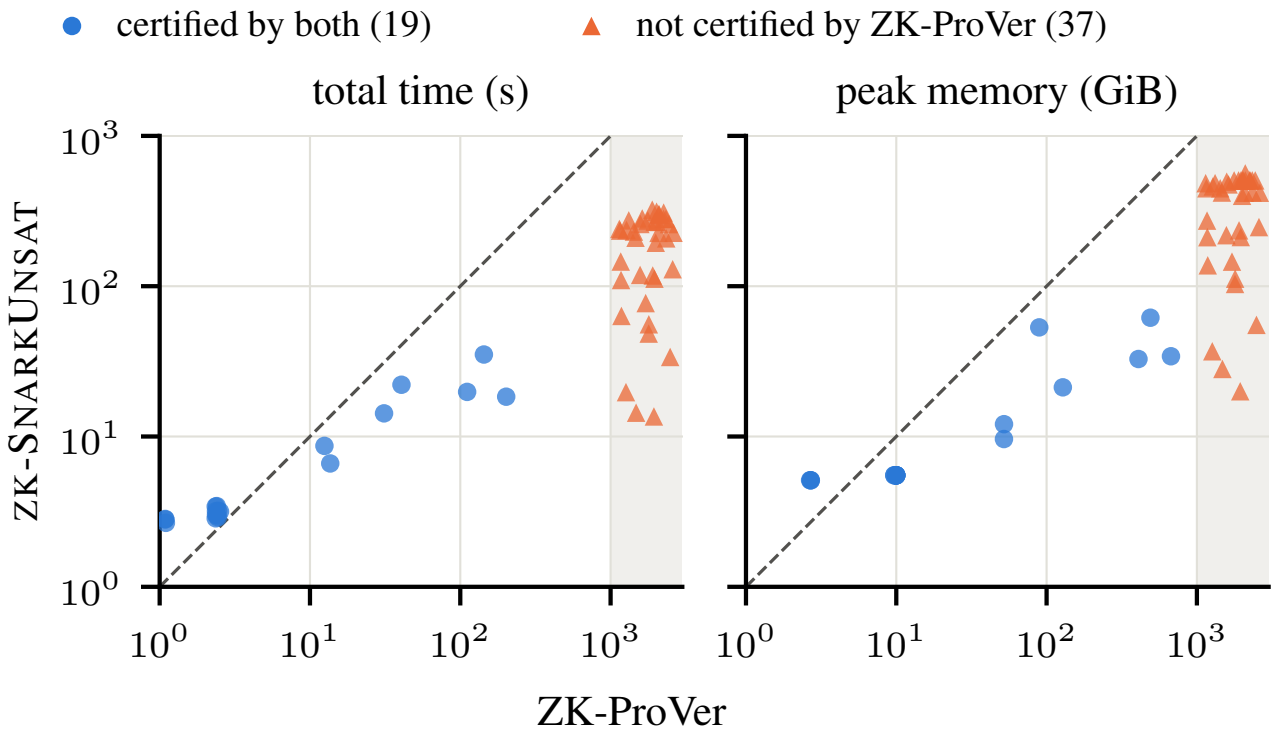}
    \caption{Proving time (left) and peak prover memory (right) of ZK-ProVer (x-axis) versus 1-shard \textsc{zk-SnarkUnsat} (y-axis) on the 56 witnesses that at
    least one of them certifies. Points below the diagonal are witnesses on
    which \textsc{zk-SnarkUnsat} is cheaper, and the grey strip at the right
    edge holds the 37 witnesses that only \textsc{zk-SnarkUnsat} certifies.}
    \label{fig:RQ1}
\end{figure}

Figure~\ref{fig:RQ1} compares the two systems on every witness that at
least one of them certifies. On the seven larger witnesses that both certify,
\textsc{zk-SnarkUnsat} is up to $11\times$ faster and uses up to
$19\times$ less memory. The other 12 belong to one family of input
formulas with fewer than 120{,}000 literals per witness, about an order of
magnitude below the $2^{20}$ rows of $T_{\mathsf{Range}}$. On them, the cost of
\textsc{zk-SnarkUnsat} is at the $T_{\mathsf{Range}}$ floor, and ZK-ProVer is
faster by up to $2.6\times$. These witnesses are also smaller than the
certificates that either system produces for them, so a succinct certificate
offers no size advantage at this scale.

\begin{figure}[t]
    \centering
    \input{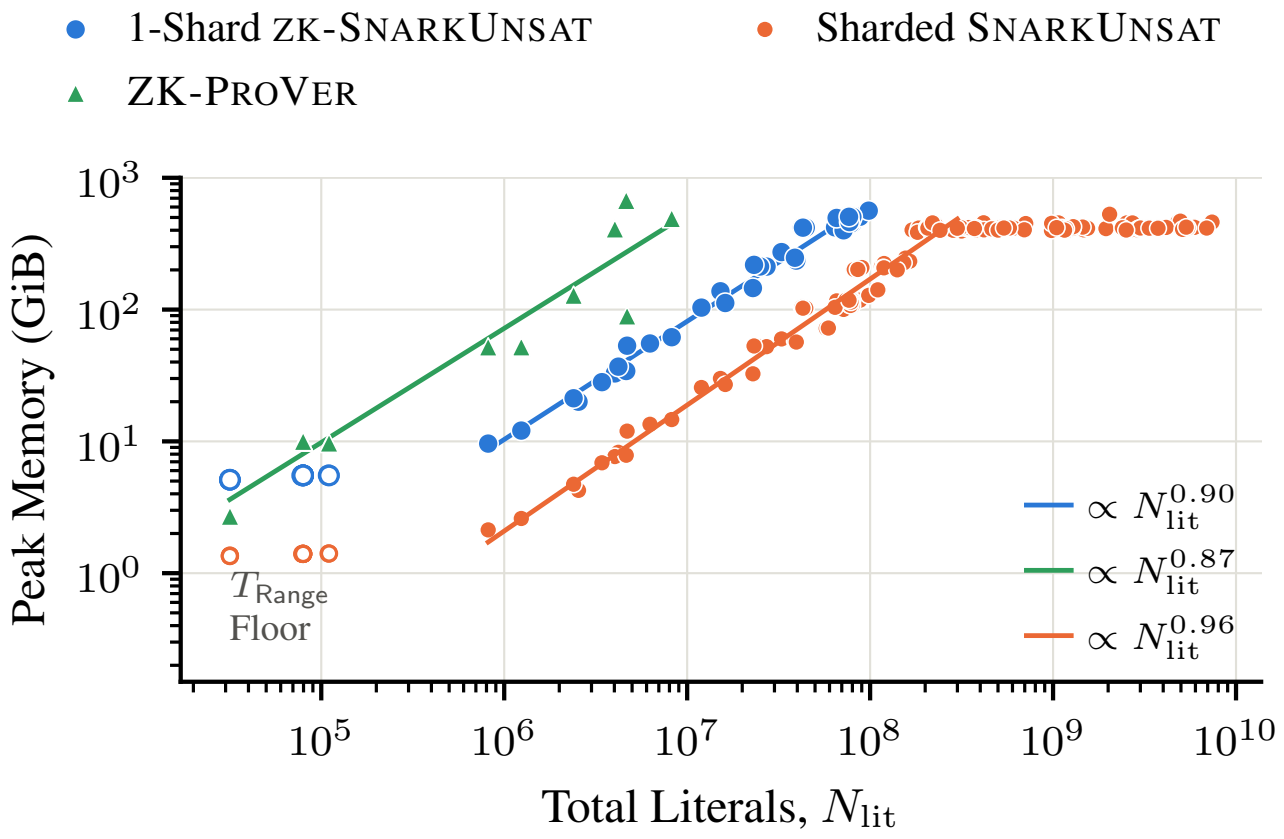}
    \caption{Peak memory against the number of
    literals in the solver-produced witness. Lines are power-law fits. Hollow
    points are witnesses with performance determined by the $T_{\mathsf{Range}}$ floor, and are excluded from
    the fits, and the memory fit of sharded \textsc{SnarkUnsat} covers its
    single-shard runs only. The ZK-ProVer fit is shown for reference; its cost is governed by the unfolded, padded witness.}
    \label{fig:RQ2-mem}
\end{figure}

\begin{figure}[t]
    \centering
    \input{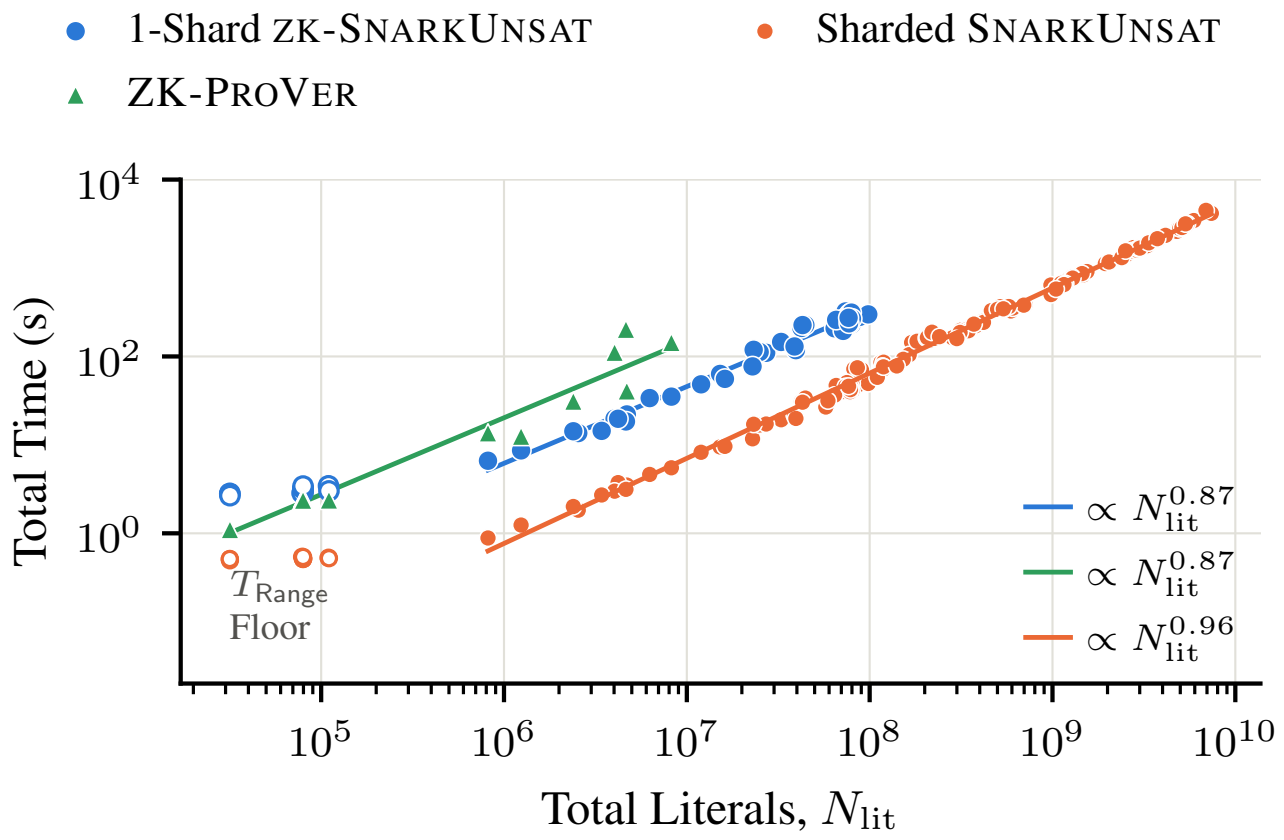}
    \caption{Total time against the number of
    literals in the solver-produced witness. Lines are power-law fits. Hollow
    points are witnesses with performance determined by the $T_{\mathsf{Range}}$ floor, and are excluded from
    the fits. The ZK-ProVer fit is shown for reference; its cost is governed by the unfolded, padded witness.}
    \label{fig:RQ2-time}
\end{figure}

\paragraph{Scaling with Witness Size.}
Figures~\ref{fig:RQ2-mem} and \ref{fig:RQ2-time} plot the peak memory and total time against
$N_{\mathrm{lit}}$ for sharded
\textsc{SnarkUnsat}, single-shard \textsc{zk-SnarkUnsat}, and ZK-ProVer (extended plots with all configurations are in Appendix~\ref{appendix:ext-eval}). For
both of our provers, $N_{\mathrm{lit}}$ predicts the cost. Above the
$T_{\mathsf{Range}}$ floor, single-shard \textsc{zk-SnarkUnsat} takes
2.7--8.1\,s and 5.6--11.8\,GiB per million literals across 44 witnesses that
span two orders of magnitude in size, and sharded
\textsc{SnarkUnsat} takes 0.47--1.08\,s per million literals across 135 witnesses. For ZK-ProVer,
$N_{\mathrm{lit}}$ does not predict the cost, which varies between 8.6\,s and
43.5\,s and between 19\,GiB and 145\,GiB per million literals across its
19 witnesses, achieving the minimum and maximum on the 7 larger instances. Two witnesses of nearly equal size show why.
\texttt{6s268r\_Iter94} (4.70 million literals, maximum clause width 10) takes
ZK-ProVer 41\,s and 89\,GiB, whereas \texttt{b21} (4.65 million literals, width
167) takes 202\,s and 672\,GiB, because the trace
of ZK-ProVer grows with the maximum clause width. \textsc{zk-SnarkUnsat}
proves them in 22\,s and 18\,s, respectively.

\paragraph{Proving under a Memory Budget.}
Under a memory budget of 700\,GiB, sharded \textsc{SnarkUnsat} certifies all but one witness. 
Of these, 86 fit within one shard and the other 61 use between 2 and 26 shards, across
which peak memory stays between 395\,GiB and 529\,GiB. Total time remains
near-linear in $N_{\mathrm{lit}}$ as the number of
shards grows, with a fitted exponent of 0.96
(Figure~\ref{fig:RQ2-time}). All but two of these 147 witnesses are certified in less than an
hour, two between an hour and $5{,}000$\,s, and the remaining witness in 5{,}520\,s.

\paragraph{Zero Knowledge via Recursion.}
Proving the shards in zero knowledge directly is costlier than proving them without it. Under the same limits, sharded
\textsc{zk-SnarkUnsat} certifies 118 witnesses. On the witnesses that both certify, \textsc{zk-SnarkUnsat} takes
3.9--9.6$\times$ longer than \textsc{SnarkUnsat}, and by extrapolation, around 16 witnesses
would not finish even within 10{,}000\,s. Recursion avoids this overhead, because only the outer proof has to be
zero-knowledge. Aggregating the shard proofs of \textsc{SnarkUnsat} and
wrapping the result in an outer zk-SNARK (Section~\ref{sec:sharding}) yields a
succinct zero-knowledge certificate for 145 witnesses under the same limits.
With an extended time limit of 10{,}000\,s, sharded \textsc{SnarkUnsat} and
recursive aggregation, with and without the outer zk-SNARK, certify all 148
witnesses.

\subsection{Certificate Size and Verification}\label{sec:eval:verification}

\paragraph{Comparison to ZK-ProVer.}
The certificates of ZK-ProVer are smaller than our single-shard ones, at
0.4--1.1\,MB against 3.7--4.4\,MB on the 19 witnesses that both certify, because they are produced with 20 FRI
queries at rate 1/8 whereas ours is produced with 256 queries at rate 1/2.

\begin{figure}
    \centering
    \input{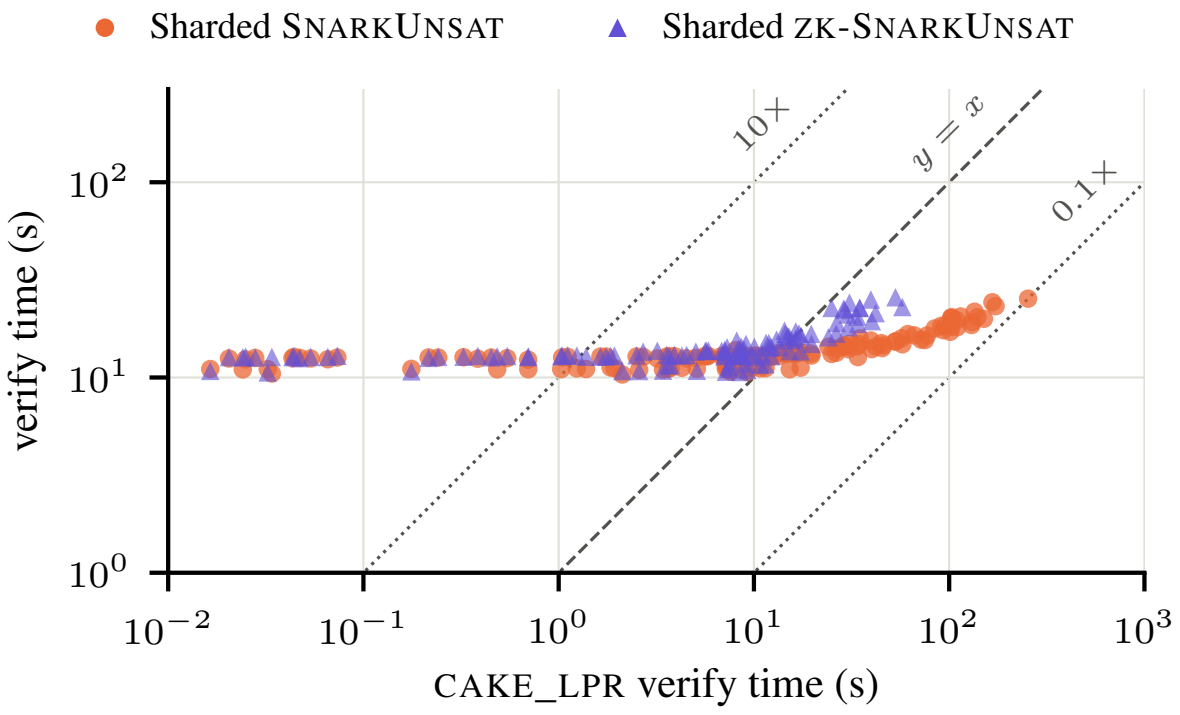}
    \caption{Verification time of \texttt{cake\_lpr} and of our Lean verifiers on sharded \textsc{SnarkUnsat} certificates and sharded \textsc{zk-SnarkUnsat} certificates.}
    \label{fig:cakelpr-vs-snarkunsat}
\end{figure}

\paragraph{Sharded Certificates.}
A sharded \textsc{SnarkUnsat} certificate contains one proof per shard, so it
grows with the number of shards. The certificates range from 2.4\,MB to 106\,MB
for witnesses that range from 19\,KB to 11\,GB. A
certificate is therefore larger than a small witness, but it is smaller than
the witness for 134 of the 148 witnesses, with a reduction of up to
$113\times$ (From an 11\,GB witness to a 97\,MB certificate). The Lean
verifier accepts every certificate in between
10.4\,s and 25.3\,s (median 12.8\,s, mean 13.8\,s), roughly independent of the
witness (Figure~\ref{fig:cakelpr-vs-snarkunsat}).

In contrast, checking the witness directly with the formally verified witness
checker 
\texttt{cake\_lpr}~\cite{THM21} takes between 0.016\,s and 253.5\,s
(median 9.5\,s, mean 29.4\,s). \texttt{cake\_lpr} is faster on 85 of the 148
witnesses and our Lean verifier on 63, and the advantage of our verifier grows
with the witness, up to
$10\times$ on the largest. Unlike \texttt{cake\_lpr}, the Lean verifier never
reads the witness. For a public formula, it additionally requires a one-time
setup per formula that recomputes the commitment to the input formula, which takes between 
45\,s and 4{,}933\,s for formulas between 8\,KB and 440\,MB. For a private
formula, the commitment is part of the statement and the verifier does not
recompute it.

\paragraph{Aggregated Certificates.}
Recursive aggregation removes the dependence of certificate size on the number
of shards. For all 148 witnesses, the aggregated certificate is roughly
2\,MB with the zero-knowledge wrap and 1.5\,MB without it. It is checked by the
recursive verifier, which our Lean theorem does not cover
(Section~\ref{sec:zk-variant}).

\section*{Acknowledgments}

We thank Alexander Viand, Hidde Lycklama, Justus Croskery,
Hugo Ye, and Nikolay Avramov for insightful discussions and
valuable feedback. This work was partially supported by the
Natural Sciences and Engineering Research Council of Canada
(NSERC) through Discovery Grants RGPIN-2025-06535 and
RGPIN-2024-05956. Computations were performed on the Trillium
supercomputer at the SciNet HPC Consortium.
SciNet is funded by Innovation, Science and Economic Development
Canada; the Digital Research Alliance of Canada; the Ontario
Research Fund: Research Excellence; and the University of Toronto.

\bibliographystyle{IEEEtran}
\bibliography{bib}

\begin{thebibliography}{10}
\providecommand{\url}[1]{#1}
\csname url@samestyle\endcsname
\providecommand{\newblock}{\relax}
\providecommand{\bibinfo}[2]{#2}
\providecommand{\BIBentrySTDinterwordspacing}{\spaceskip=0pt\relax}
\providecommand{\BIBentryALTinterwordstretchfactor}{4}
\providecommand{\BIBentryALTinterwordspacing}{\spaceskip=\fontdimen2\font plus
\BIBentryALTinterwordstretchfactor\fontdimen3\font minus
  \fontdimen4\font\relax}
\providecommand{\BIBforeignlanguage}[2]{{%
\expandafter\ifx\csname l@#1\endcsname\relax
\typeout{** WARNING: IEEEtran.bst: No hyphenation pattern has been}%
\typeout{** loaded for the language `#1'. Using the pattern for}%
\typeout{** the default language instead.}%
\else
\language=\csname l@#1\endcsname
\fi
#2}}
\providecommand{\BIBdecl}{\relax}
\BIBdecl

\bibitem{MU21}
L.~d. Moura and S.~Ullrich, ``The lean 4 theorem prover and programming
  language,'' in \emph{Automated Deduction -- CADE 28}.\hskip 1em plus 0.5em
  minus 0.4em\relax Cham: Springer International Publishing, 2021, pp.
  625--635.

\bibitem{BBC+25}
\BIBentryALTinterwordspacing
H.~B{\"o}ving, S.~Bhat, L.~Cicolini, A.~Keizer, L.~Frenot, A.~Mohamed,
  L.~Stefanesco, H.~Khan, J.~Clune, C.~Barrett, and T.~Grosser, ``Interactive
  bitvector reasoning using verified bit-blasting,'' \emph{Proc. ACM Program.
  Lang.}, vol.~9, no. OOPSLA2, Oct. 2025. [Online]. Available:
  \url{https://doi.org/10.1145/3763167}
\BIBentrySTDinterwordspacing

\bibitem{BBB+22}
\BIBentryALTinterwordspacing
H.~Barbosa, C.~Barrett, M.~Brain, G.~Kremer, H.~Lachnitt, M.~Mann, A.~Mohamed,
  M.~Mohamed, A.~Niemetz, A.~N{\"o}tzli, A.~Ozdemir, M.~Preiner, A.~Reynolds,
  Y.~Sheng, C.~Tinelli, and Y.~Zohar, ``cvc5: A versatile and
  industrial-strength smt solver,'' in \emph{Proc. of TACAS}.\hskip 1em plus
  0.5em minus 0.4em\relax Berlin, Heidelberg: Springer-Verlag, 2022, p.
  415–442. [Online]. Available:
  \url{https://doi.org/10.1007/978-3-030-99524-9_24}
\BIBentrySTDinterwordspacing

\bibitem{DB08}
L.~De~Moura and N.~Bj{\o}rner, ``Z3: an efficient smt solver,'' in \emph{Proc.
  of TACAS}.\hskip 1em plus 0.5em minus 0.4em\relax Berlin, Heidelberg:
  Springer-Verlag, 2008, p. 337–340.

\bibitem{KT14}
D.~Kroening and M.~Tautschnig, ``Cbmc -- c bounded model checker,'' in
  \emph{Tools and Algorithms for the Construction and Analysis of Systems},
  E.~{\'A}brah{\'a}m and K.~Havelund, Eds.\hskip 1em plus 0.5em minus
  0.4em\relax Springer Berlin Heidelberg, 2014, pp. 389--391.

\bibitem{KST23}
\BIBentryALTinterwordspacing
D.~Kroening, P.~Schrammel, and M.~Tautschnig, ``Cbmc: The c bounded model
  checker,'' 2023. [Online]. Available: \url{https://arxiv.org/abs/2302.02384}
\BIBentrySTDinterwordspacing

\bibitem{BLB10}
R.~Brummayer, F.~Lonsing, and A.~Biere, ``Automated testing and debugging of
  sat and qbf solvers,'' in \emph{Proc. of SAT}, 2010, pp. 44--57.

\bibitem{H18}
M.~J.~H. Heule, ``Schur number five,'' in \emph{Proc. of AAAI}, ser.
  AAAI'18/IAAI'18/EAAI'18.\hskip 1em plus 0.5em minus 0.4em\relax AAAI Press,
  2018.

\bibitem{HKM16}
M.~J.~H. Heule, O.~Kullmann, and V.~W. Marek, ``Solving and verifying the
  boolean pythagorean triples problem via cube-and-conquer,'' in \emph{Proc. of
  SAT}.\hskip 1em plus 0.5em minus 0.4em\relax Springer International
  Publishing, 2016, pp. 228--245.

\bibitem{BZG+26}
\BIBentryALTinterwordspacing
R.~Babbush, A.~Zalcman, C.~Gidney, M.~Broughton, T.~Khattar, H.~Neven,
  T.~Bergamaschi, J.~Drake, and D.~Boneh, ``Securing elliptic curve
  cryptocurrencies against quantum vulnerabilities: Resource estimates and
  mitigations,'' \emph{PRX Quantum}, vol.~7, p. 031001, Aug 2026. [Online].
  Available: \url{https://link.aps.org/doi/10.1103/j3xf-bw18}
\BIBentrySTDinterwordspacing

\bibitem{KLM+26}
\BIBentryALTinterwordspacing
A.~Karthikeyan, H.~Liu, K.~S. Meel, and N.~Luo, ``{ Towards Practical
  Zero-Knowledge Proof for PSPACE },'' in \emph{Proc. of IEEE S\&P}.\hskip 1em
  plus 0.5em minus 0.4em\relax Los Alamitos, CA, USA: IEEE Computer Society,
  May 2026, pp. 1842--1861. [Online]. Available:
  \url{https://doi.ieeecomputersociety.org/10.1109/SP63933.2026.00041}
\BIBentrySTDinterwordspacing

\bibitem{ACJ+17}
S.~Akshay, S.~Chakraborty, A.~K. John, and S.~Shah, ``Towards parallel boolean
  functional synthesis,'' in \emph{Proc. of TACAS}, A.~Legay and T.~Margaria,
  Eds.\hskip 1em plus 0.5em minus 0.4em\relax Berlin, Heidelberg: Springer
  Berlin Heidelberg, 2017, pp. 337--353.

\bibitem{GMR85}
S.~Goldwasser, S.~Micali, and C.~Rackoff, ``The knowledge complexity of
  interactive proof-systems,'' in \emph{Proc. of STOC}.\hskip 1em plus 0.5em
  minus 0.4em\relax Association for Computing Machinery, 1985, p. 291–304.

\bibitem{BCCT12}
\BIBentryALTinterwordspacing
N.~Bitansky, R.~Canetti, A.~Chiesa, and E.~Tromer, ``From extractable collision
  resistance to succinct non-interactive arguments of knowledge, and back
  again,'' in \emph{Proc. of ITCS'12}.\hskip 1em plus 0.5em minus 0.4em\relax
  Association for Computing Machinery, 2012, p. 326–349. [Online]. Available:
  \url{https://doi.org/10.1145/2090236.2090263}
\BIBentrySTDinterwordspacing

\bibitem{BBHR18}
\BIBentryALTinterwordspacing
E.~Ben-Sasson, I.~Bentov, Y.~Horesh, and M.~Riabzev, ``Scalable, transparent,
  and post-quantum secure computational integrity,'' Cryptology {ePrint}
  Archive, Paper 2018/046, 2018. [Online]. Available:
  \url{https://eprint.iacr.org/2018/046}
\BIBentrySTDinterwordspacing

\bibitem{KWLL25}
\BIBentryALTinterwordspacing
J.~Ke, H.~Wei, R.~Liu, and G.~Li, ``{ZK}-{ProVer}: Non-interactive
  zero-knowledge certification for {SAT}-based program verification,''
  Cryptology {ePrint} Archive, Paper 2025/1152, 2025. [Online]. Available:
  \url{https://eprint.iacr.org/2025/1152}
\BIBentrySTDinterwordspacing

\bibitem{LAH+22}
\BIBentryALTinterwordspacing
N.~Luo, T.~Antonopoulos, W.~R. Harris, R.~Piskac, E.~Tromer, and X.~Wang,
  ``Proving unsat in zero knowledge,'' in \emph{Proc. of ACM CCS}, ser. CCS
  '22.\hskip 1em plus 0.5em minus 0.4em\relax Association for Computing
  Machinery, 2022, p. 2203–2217. [Online]. Available:
  \url{https://doi.org/10.1145/3548606.3559373}
\BIBentrySTDinterwordspacing

\bibitem{CHH+17}
L.~Cruz-Filipe, M.~J.~H. Heule, W.~A. Hunt, M.~Kaufmann, and P.~Schneider-Kamp,
  ``Efficient certified rat verification,'' in \emph{Proc. of CADE}.\hskip 1em
  plus 0.5em minus 0.4em\relax Springer International Publishing, 2017, pp.
  220--236.

\bibitem{PFB23}
\BIBentryALTinterwordspacing
F.~Pollitt, M.~Fleury, and A.~Biere, ``{Faster LRAT Checking Than Solving with
  CaDiCaL},'' in \emph{Proc. of SAT}, ser. Leibniz International Proceedings in
  Informatics (LIPIcs), vol. 271.\hskip 1em plus 0.5em minus 0.4em\relax
  Schloss Dagstuhl -- Leibniz-Zentrum f{\"u}r Informatik, 2023, pp.
  21:1--21:12. [Online]. Available:
  \url{https://drops.dagstuhl.de/entities/document/10.4230/LIPIcs.SAT.2023.21}
\BIBentrySTDinterwordspacing

\bibitem{H22}
\BIBentryALTinterwordspacing
U.~Haböck, ``Multivariate lookups based on logarithmic derivatives,''
  Cryptology {ePrint} Archive, Paper 2022/1530, 2022. [Online]. Available:
  \url{https://eprint.iacr.org/2022/1530}
\BIBentrySTDinterwordspacing

\bibitem{SATCompetition2025}
\BIBentryALTinterwordspacing
C.~Codel, K.~Fazekas, M.~J.~H. Heule, and M.~Iser, Eds., \emph{Proceedings of
  {SAT} {C}ompetition 2025: Solver and Benchmark Descriptions}, 2025. [Online].
  Available: \url{https://doi.org/10.34726/10379}
\BIBentrySTDinterwordspacing

\bibitem{ZM03}
L.~Zhang and S.~Malik, ``Validating sat solvers using an independent
  resolution-based checker: Practical implementations and other applications,''
  in \emph{Proc. of DATE}.\hskip 1em plus 0.5em minus 0.4em\relax IEEE Computer
  Society, 2003, p. 10880.

\bibitem{GN03}
E.~Goldberg and Y.~Novikov, ``Verification of proofs of unsatisfiability for
  cnf formulas,'' in \emph{Proc. of DATE}.\hskip 1em plus 0.5em minus
  0.4em\relax IEEE Computer Society, 2003, p. 10886.

\bibitem{G08}
A.~V. Gelder, ``Verifying rup proofs of propositional unsatisfiability,'' in
  \emph{Proc. of ISAIM}, 2008.

\bibitem{B21}
\BIBentryALTinterwordspacing
E.~Ben-Sasson, ``{ethSTARK} documentation,'' Cryptology {ePrint} Archive, Paper
  2021/582, 2021. [Online]. Available: \url{https://eprint.iacr.org/2021/582}
\BIBentrySTDinterwordspacing

\bibitem{BBHR18FRI}
\BIBentryALTinterwordspacing
E.~Ben-Sasson, I.~Bentov, Y.~Horesh, and M.~Riabzev, ``{Fast Reed-Solomon
  Interactive Oracle Proofs of Proximity},'' in \emph{Proc. of ICALP}, ser.
  LIPIcs, vol. 107.\hskip 1em plus 0.5em minus 0.4em\relax Dagstuhl, Germany:
  Schloss Dagstuhl -- Leibniz-Zentrum f{\"u}r Informatik, 2018, pp.
  14:1--14:17. [Online]. Available:
  \url{https://drops.dagstuhl.de/entities/document/10.4230/LIPIcs.ICALP.2018.14}
\BIBentrySTDinterwordspacing

\bibitem{BCS16}
E.~Ben-Sasson, A.~Chiesa, and N.~Spooner, ``Interactive oracle proofs,'' in
  \emph{Theory of Cryptography}, M.~Hirt and A.~Smith, Eds.\hskip 1em plus
  0.5em minus 0.4em\relax Berlin, Heidelberg: Springer Berlin Heidelberg, 2016,
  pp. 31--60.

\bibitem{Plonky3}
{Plonky3 Library Contributors}, ``Plonky3: A toolkit for polynomial iops
  (piops),'' \url{https://github.com/Plonky3/Plonky3}, 2026.

\bibitem{LOB24}
\BIBentryALTinterwordspacing
E.~Laufer, A.~Ozdemir, and D.~Boneh, ``zkpi: Proving lean theorems in
  zero-knowledge,'' in \emph{Proc. of ACM SIGSAC CCS}.\hskip 1em plus 0.5em
  minus 0.4em\relax New York, NY, USA: Association for Computing Machinery,
  2024, p. 4301–4315. [Online]. Available:
  \url{https://doi.org/10.1145/3658644.3670322}
\BIBentrySTDinterwordspacing

\bibitem{LKA+24}
\BIBentryALTinterwordspacing
D.~Luick, J.~C. Kolesar, T.~Antonopoulos, W.~R. Harris, J.~Parker, R.~Piskac,
  E.~Tromer, X.~Wang, and N.~Luo, ``{ZKSMT}: A {VM} for proving {SMT} theorems
  in zero knowledge,'' in \emph{Proc. of USENIX Security}.\hskip 1em plus 0.5em
  minus 0.4em\relax Philadelphia, PA: USENIX Association, Aug. 2024, pp.
  3837--3845. [Online]. Available:
  \url{https://www.usenix.org/conference/usenixsecurity24/presentation/luick}
\BIBentrySTDinterwordspacing

\bibitem{SHJ26}
\BIBentryALTinterwordspacing
S.~Shen, Z.~Huang, and C.~Jin, ``Proving circuit functional equivalence in zero
  knowledge,'' 2026. [Online]. Available:
  \url{https://arxiv.org/abs/2601.11173}
\BIBentrySTDinterwordspacing

\bibitem{BGS+26}
\BIBentryALTinterwordspacing
P.~Berrang, M.~Giacobbe, J.~Swales, and X.~Yang, ``Zero-knowledge model
  checking,'' 2026. [Online]. Available: \url{https://arxiv.org/abs/2605.00487}
\BIBentrySTDinterwordspacing

\bibitem{JHB12}
M.~J\"{a}rvisalo, M.~J.~H. Heule, and A.~Biere, ``Inprocessing rules,'' in
  \emph{Proc. of IJCAR}.\hskip 1em plus 0.5em minus 0.4em\relax
  Springer-Verlag, 2012, p. 355–370.

\bibitem{HHW13}
M.~J.~H. Heule, W.~A. Hunt, and N.~Wetzler, ``Verifying refutations with
  extended resolution,'' in \emph{Proc. of CADE}.\hskip 1em plus 0.5em minus
  0.4em\relax Springer-Verlag, 2013, p. 345–359.

\bibitem{HHW13DRUP}
M.~J. Heule, W.~A. Hunt, and N.~Wetzler, ``Trimming while checking clausal
  proofs,'' in \emph{Proc. of FMCAD}, 2013, pp. 181--188.

\bibitem{WHH14}
N.~Wetzler, M.~J.~H. Heule, and W.~A. Hunt, ``Drat-trim: Efficient checking and
  trimming using expressive clausal proofs,'' in \emph{Proc. of SAT}.\hskip 1em
  plus 0.5em minus 0.4em\relax Springer International Publishing, 2014, pp.
  422--429.

\bibitem{CMS17}
L.~Cruz-Filipe, J.~Marques-Silva, and P.~Schneider-Kamp, ``Efficient certified
  resolution proof checking,'' in \emph{Proc. of TACAS}.\hskip 1em plus 0.5em
  minus 0.4em\relax Springer-Verlag, 2017, p. 118–135.

\bibitem{BCH22}
S.~Baek, M.~Carneiro, and M.~J.~H. Heule, ``A flexible proof format for sat
  solver-elaborator communication,'' \emph{Logical Methods in Computer
  Science}, vol.~18, no.~2, 2022.

\bibitem{THM21}
Y.~K. Tan, M.~J.~H. Heule, and M.~O. Myreen, ``cake{\_}lpr: Verified
  propagation redundancy checking in cakeml,'' in \emph{Proc. of TACAS}.\hskip
  1em plus 0.5em minus 0.4em\relax Cham: Springer International Publishing,
  2021, pp. 223--241.

\bibitem{FKL+21}
N.~Franzese, J.~Katz, S.~Lu, R.~Ostrovsky, X.~Wang, and C.~Weng,
  ``Constant-overhead zero-knowledge for ram programs,'' in \emph{Proc. of
  CCS}.\hskip 1em plus 0.5em minus 0.4em\relax ACM, 2021, p. 178–191.

\bibitem{KKMA26}
\BIBentryALTinterwordspacing
A.~Karthikeyan, E.~Kharitonov, K.~S. Meel, and A.~Hithnawi, ``Scaling zero
  knowledge unsat verification via normalized chaining,'' 2026. [Online].
  Available: \url{https://arxiv.org/abs/2609.19353}
\BIBentrySTDinterwordspacing

\bibitem{BFF+24}
A.~Biere, T.~Faller, K.~Fazekas, M.~Fleury, N.~Froleyks, and F.~Pollitt,
  ``{CaDiCaL 2.0},'' in \emph{Proc. of {CAV}}, 2024, pp. 133--152.

\bibitem{CET+24}
S.~Chaliasos, J.~Ernstberger, D.~Theodore, D.~Wong, M.~Jahanara, and
  B.~Livshits, ``Sok: what don't we know? understanding security
  vulnerabilities in snarks,'' in \emph{Proceedings of the 33rd USENIX
  Conference on Security Symposium}, ser. SEC '24.\hskip 1em plus 0.5em minus
  0.4em\relax USA: USENIX Association, 2024.

\bibitem{GKS23}
\BIBentryALTinterwordspacing
L.~Grassi, D.~Khovratovich, and M.~Schofnegger, ``Poseidon2: A faster version
  of the poseidon hash function,'' in \emph{Progress in Cryptology -
  AFRICACRYPT 2023: 14th International Conference on Cryptology in Africa,
  Sousse, Tunisia, July 19–21, 2023, Proceedings}.\hskip 1em plus 0.5em minus
  0.4em\relax Springer-Verlag, 2023, p. 177–203. [Online]. Available:
  \url{https://doi.org/10.1007/978-3-031-37679-5_8}
\BIBentrySTDinterwordspacing

\bibitem{P3Recursion}
{Plonky3-Recursion Library Contributors}, ``Plonky3-recursion,''
  \url{https://github.com/Plonky3/Plonky3-recursion}, 2026.

\bibitem{FS87}
A.~Fiat and A.~Shamir, ``How to prove yourself: Practical solutions to
  identification and signature problems,'' in \emph{Advances in Cryptology ---
  CRYPTO' 86}, A.~M. Odlyzko, Ed.\hskip 1em plus 0.5em minus 0.4em\relax
  Berlin, Heidelberg: Springer Berlin Heidelberg, 1987, pp. 186--194.

\end{thebibliography}

\appendices
\section{Protocol Soundness}\label{appendix:soundness-and-parameters}

This appendix provides further detail and completes the soundness statement of Section~\ref{sec:protocol-analysis}.
We first begin by stating our concrete parameters under which the $T/2^{128}$ bound of Theorem~\ref{thm:verifier-soundness} holds.
We then state its counterpart for \textsc{ZK-SnarkUnsat}, where the verifier holds only a commitment to the formula, so soundness is phrased in terms of an opening of that commitment.

\paragraph{Parameters.}\label{sec:parameters}
Our RAP is implemented for the Goldilocks field $\F_p$, where $p = 2^{64} - 2^{32} + 1$, and challenges are
drawn from its cubic extension field. Merkle trees and Fiat--Shamir~\cite{FS87}
use Poseidon2~\cite{GKS23} over $\F_p^{12}$ with six-element digests. FRI runs at
rate $1/2$ with 256 queries and 22 bits of grinding, and its soundness is analyzed in the
unique-decoding regime. The range table has
$b = 2^{20}$ rows. Since each row in a table performs a constant 
number of lookups, the verifier rejects certificates with table sizes indicating 
that over $2^{55}$ lookups might have been performed.

\paragraph{Committed formula.}
For a private formula, the statement is the commitment $\mathsf{com}(\varphi)$
of Section~\ref{sec:zk-variant}: the height of $T_{\mathsf{Input}}$ and the
root of the hiding commitment to its rows. The verifier
$\mathcal{V}_{\mathsf{zk}}$ of \textsc{zk-SnarkUnsat} never sees $\varphi$,
so soundness is stated for a prover that also outputs an \emph{opening} $o$
of the commitment. We write $\mathsf{com}(o)$
for the commitment computed from $o$.

\begin{theorem}[Adaptive soundness, committed formula]\label{thm:verifier-soundness-committed}
Let $\mathcal{A}$ be any algorithm that queries a permutation $\pi$ of
$\F_p^{12}$ and its inverse and outputs an opening $o$ and a certificate $c$,
and let $T$ bound the permutation queries of $\mathcal{A}$, of the computation
of $\mathsf{com}(o)$ and of $\mathcal{V}_{\mathsf{zk}}$ together on every
execution. Then, for uniform $\pi$, the probability that
$\mathcal{V}_{\mathsf{zk}}^{\pi}(\mathsf{com}(o), c)$ accepts while $o$ is
not the opening to an unsatisfiable formula is at most $T/2^{128}$.
\end{theorem}

The opening is only used for stating the theorem: the prover never reveals it.
The theorem implies that whoever holds an opening of a commitment for which a
certificate was accepted knows that the formula it opens to is unsatisfiable,
and that an accepted commitment cannot be opened to rows that encode no
formula. Similar to Theorem~\ref{thm:verifier-soundness}, the proof is
machine-checked in Lean, models Poseidon2 as a random permutation, and
covers soundness only. The hiding property of the formula in this protocol is not machine-checked (Section~\ref{sec:lean-soundness}).

\section{Proofs}\label{appendix:supporting-proofs}

We present a proof that a resolution chain can be justified by an RUP chain of either the same length or shorter by reversing the order of the premises that form the resolution chain.

\begin{proposition}
    A resolution chain $C'_1, \dots, C'_k$ justifying a clause $C_r$ can be checked through RUP, with the RUP chain given by reversing the order of the premises of the resolution chain and possibly reaching a conflict earlier.
\end{proposition}

\begin{proof}
    Let $R_0 := C'_1$ and $R_i := R_{i-1} \odot C'_{i+1}$ for $1 \le i \le k-1$, so that $R_{k-1} = C_r$, and let $p_i \in C'_{i+1}$ be the literal resolved upon in step $i$. Then
    \begin{equation}\label{eq:inclusions}
        C'_{i+1} \setminus \{p_i\} \subseteq R_i
        \qquad\text{and}\qquad
        R_{i-1} \subseteq R_i \cup \{\lnot p_i\}.
    \end{equation}
    Starting from $\gamma = \{\lnot \ell : \ell \in C_r\}$, process $C'_k, \dots, C'_1$ in this order. We claim that, unless $\gamma$ already contains a conflict, it falsifies $R_i$ when $C'_{i+1}$ is reached. This holds initially, since $R_{k-1} = C_r$ (a conflict at this point would mean that $C_r$ is tautological). If it holds for some $i \ge 1$, then by the first inclusion, every literal of $C'_{i+1}$ other than $p_i$ is falsified. So either $C'_{i+1}$ is falsified, which is a conflict, or it is unit and propagates $p_i$, after which $\gamma$ falsifies $R_{i-1}$ by the second inclusion (which, by the first inclusion, implies that all literals of $C'_{i}$ except at most one are falsified by $\gamma$). If no conflict occurs before $C'_1$, then $\gamma$ falsifies $R_0 = C'_1$, which is a conflict. Hence a prefix of $C'_k, \dots, C'_1$ is an RUP chain for $C_r$.
\end{proof}

\section{Extended Evaluation}\label{appendix:ext-eval}

\begin{figure}
    \centering
    \input{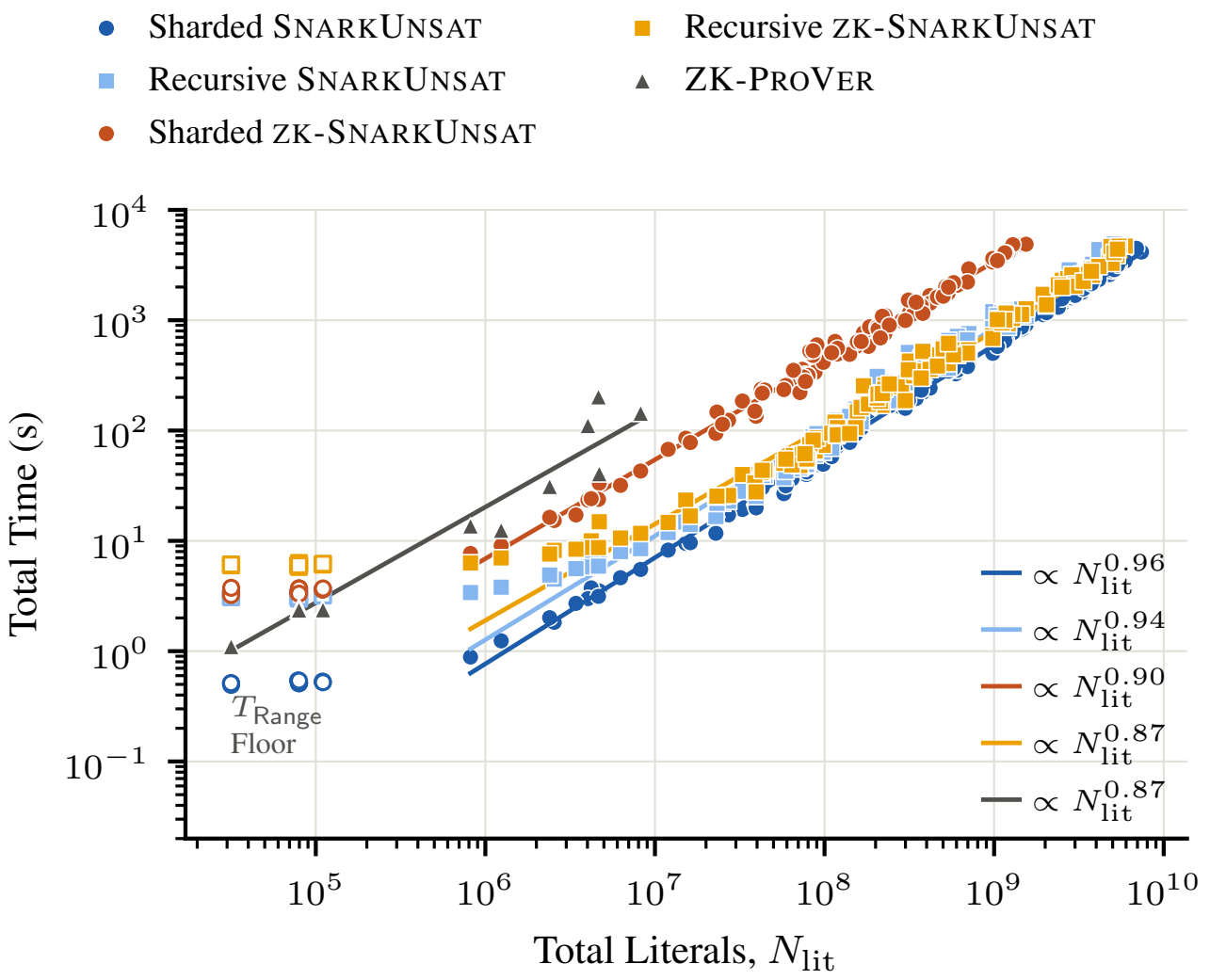}
    \caption{Total time against $N_{\mathsf{lit}}$, for all prover configurations. Lines are power-law fits. Hollow
    points are witnesses with performance determined by the
    $T_{\mathsf{Range}}$ floor, and are excluded from the fits.}
    \label{fig:RQ2-ext-time}
\end{figure}

\begin{figure}
    \centering
    \input{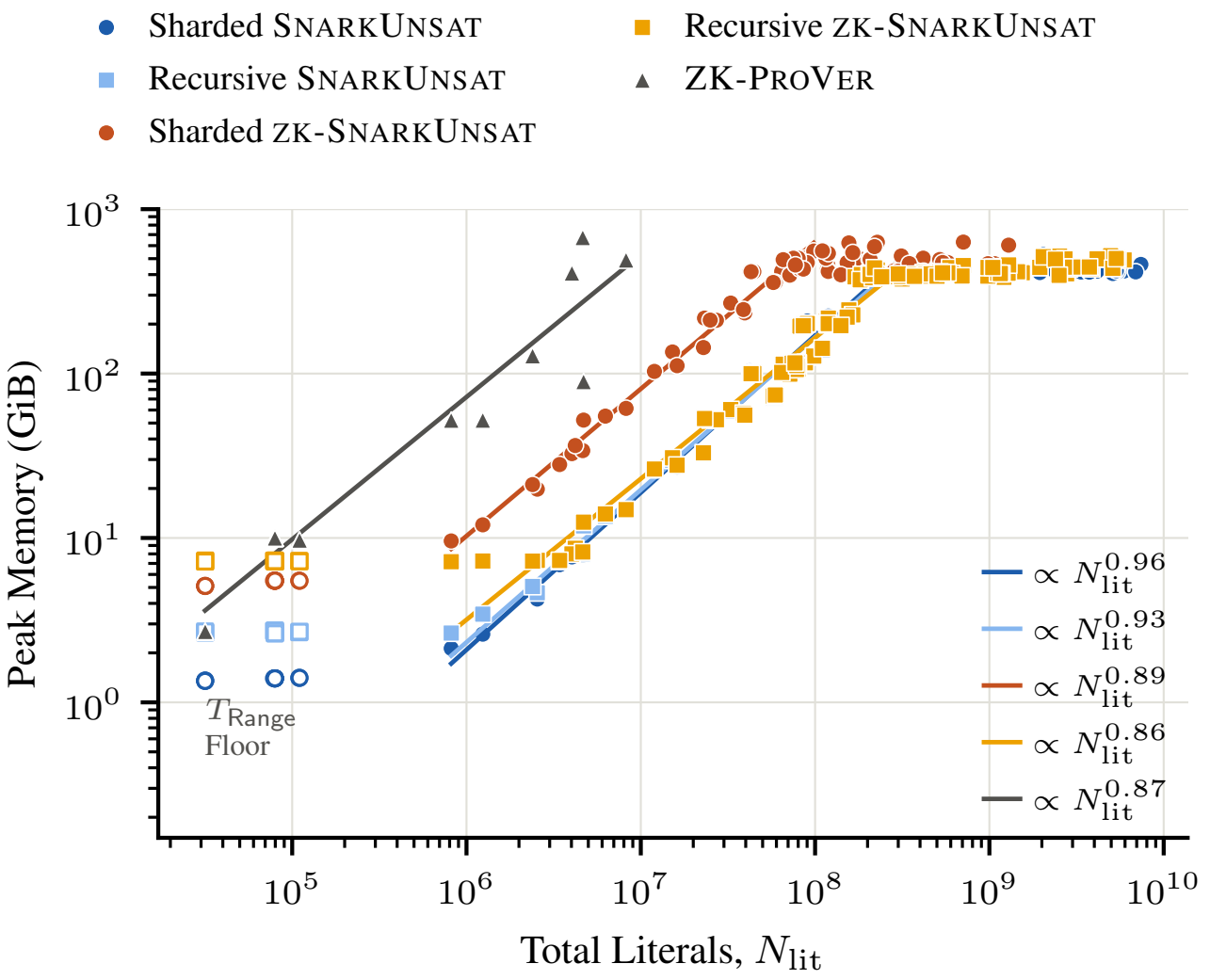}
    \caption{Peak memory against $N_{\mathsf{lit}}$, for all prover configurations. Lines are power-law fits. Hollow
    points are witnesses with performance determined by the
    $T_{\mathsf{Range}}$ floor, and are excluded from the fits.}
    \label{fig:RQ2-ext-mem}
\end{figure}

We present Figures~\ref{fig:RQ2-ext-mem} and \ref{fig:RQ2-ext-time} which extend
Figures~\ref{fig:RQ2-mem} and \ref{fig:RQ2-time} from
Section~\ref{sec:eval:scalability} to every prover configuration that we
evaluate. In addition to sharded \textsc{SnarkUnsat} and ZK-ProVer, they include
sharded \textsc{zk-SnarkUnsat}, which proves every shard in zero knowledge, and
the two recursive configurations of Section~\ref{sec:sharding}: recursive
\textsc{SnarkUnsat}, which aggregates the shard proofs into a single proof, and
recursive \textsc{zk-SnarkUnsat}, which additionally wraps the aggregated proof
in an outer zk-SNARK. Figure~\ref{fig:RQ2-ext-mem} shows the peak memory of
each configuration against $N_{\mathrm{lit}}$, and
Figure~\ref{fig:RQ2-ext-time} shows the total time. As in
Section~\ref{sec:eval:scalability}, the cost of all four of our configurations
follows $N_{\mathrm{lit}}$ above the $T_{\mathsf{Range}}$ floor, with fitted
exponents between 0.86 and 0.96 for memory and between 0.87 and 0.96 for time.
Because ZK-ProVer's proving cost is driven by the unfolded and padded witness, its resource use follows the witness size overhead observed in Section~\ref{sec:unfolding-and-padding-overhead}.

\end{document}